\documentclass[aps,prl,reprint,floatfix,amsmath,amssymb]{revtex4-2}

\usepackage[utf8]{inputenc}
\usepackage[T1]{fontenc}
\usepackage{mathptmx}
\usepackage{amsmath,amssymb,bm,graphicx,color}
\usepackage[hidelinks]{hyperref}
\usepackage{placeins}

\newcommand\tbbint{{-\mkern -16mu\int}}
\newcommand\dbbint{{-\mkern -19mu\int}}
\newcommand\bbint{{\mathchoice{\dbbint}{\tbbint}{\tbbint}{\tbbint}}}

\begin{document}

\title{Stability of Quasicrystals in Systems with Two Length Scales}

\author{Xin Wang}
\affiliation{School of Mathematics, Xi'an University of Technology, Xi'an, Shaanxi 710048, China}
\author{An-Chang Shi}
\email{shi@mcmaster.ca}
\affiliation{Department of Physics and Astronomy, McMaster University, Hamilton, Ontario L8S 4M1, Canada}
\author{Kai Jiang}
\email{kaijiang@whu.edu.cn}
\affiliation{Wuhan Institute for Math \& AI, Wuhan University, Wuhan, Hubei 430072, China}
%\date{\today}

\begin{abstract}
The existence of two characteristic length scales is central to the formation of quasicrystals. Yet how the shape of the effective interaction affects quasicrystal stability at fixed length scales remains unclear. To address this question, we use a Landau model whose Fourier-space interaction has two minima at fixed wavenumbers. We find that unequal depths of the two minima narrow the quasicrystal stability region by raising the energy cost of density waves on one of the two required shells. For equally deep minima separated by a low barrier, cubic couplings to density waves at other wavenumbers can stabilize periodic phases. Raising this barrier, however, increases the cost of these waves and broadens the quasicrystal stability region.
\end{abstract}
\maketitle

%\textit{Introduction.}---
Since their discovery in metallic alloys \cite{shechtman1984metallic,Eberhard2004Twenty}, quasicrystals (QCs) have been found in a variety of soft-matter systems, including supramolecular dendrimers \cite{Zeng2004SupramolecularDL,Zeng2023ACL,Liu2022ExpandingQI}, star and multiblock copolymers \cite{hayashida2007poly,Zhang2012DodecagonalQM,Gillard2016DodecagonalQO,suzuki2022the}, colloids \cite{Gao2025Direct}, and soft-core or binary particle systems \cite{Reinhardt2016SelfassemblyOT,Zu2017Forming,Scacchi2020QuasicrystalFI}. The occurrence of quasiperiodic order in systems differing considerably in chemical composition and in the size of the constituent building blocks suggests a common mechanism for the formation of QCs. A natural question is what features of the effective interactions between the building blocks give rise to quasiperiodic order.

Landau theory provides a useful theoretical framework for addressing this question \cite{lifshitz2007soft}. At the mean-field level, the Fourier transform of the effective interaction, $\hat G(k)$, enters the quadratic term of the Landau free energy as the \emph{interaction kernel}. Since the kernel determines the interaction energy of a density wave of wavenumber $k$ and given amplitude, the preferred wavenumbers correspond to the minima of the kernel \cite{Brazovskii1975PhaseTransition,Mermin1985MeanFieldQuasicrystallineOrder}. Using a minimal Landau theory, Lifshitz and Petrich showed that three-wave couplings between two preferred shells can stabilize a QC provided that the ratio of the wavenumbers at the two minima is consistent with the geometry of the QC \cite{lifshitz1997theoretical,lifshitz2007soft}. This two-length-scale mechanism has been confirmed by density functional theory \cite{Archer2013QuasicrystallineOA,Scacchi2020QuasicrystalFI}, Landau and phase-field models \cite{jiang2015stability,Jiang2017StabilityOI,Subramanian2016ThreeDimensionalIP}, molecular dynamics \cite{Engel2007SelfassemblyOM,barkan2014control,Ryltsev2017Universal}, and Monte Carlo simulations \cite{Dotera2014}. These studies suggest that QCs may be obtained by designing molecules or particles whose effective interactions are characterized by two length scales~\cite{Nap2003SelfassemblingBC,Li2009TheoryOH,joseph2023design,Lindquist2018Inverse}.

\begin{figure}[tb]
\centering\includegraphics[width=\columnwidth]{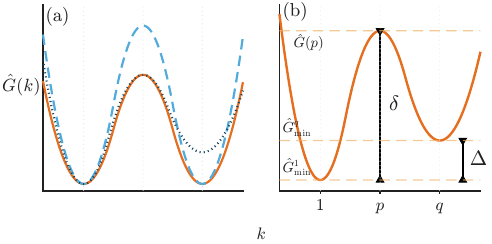}
\caption{Interaction kernels with the same two preferred wavenumbers. (a) Fixing the minima at $k=1$ and $k=q$ leaves the well depths, barrier height, and overall kernel shape undetermined. The solid, dashed, and dotted curves are calculated from Eq.~(\ref{eq:kernel}) with $(\Delta,\delta)=(0,0.62)$, $(0,0.90)$, and $(0.18,0.62)$, respectively. (b) The two parameters used to characterize the kernel are the depth difference $\Delta=\hat G_{\min}^{q}-\hat G_{\min}^{1}$ and the barrier height $\delta=\hat G(p)-\min\{\hat G(1),\hat G(q)\}$, where $k=p$ marks the barrier peak.}
\label{fig:hatG}
\end{figure}

Ratliff \textit{et al.} showed that quasicrystal stability can depend on the interaction at other wavenumbers even when the systems compared have identical linear growth rates at each preferred wavenumber~\cite{Ratliff2019WhichWN}. Pattern selection also depends on weakly damped modes without direct forcing in Faraday-wave quasipatterns~\cite{Rucklidge_2009} and on finite off-shell penalties in Lifshitz--Petrich-type models~\cite{jiang2015stability,Savitz_2018,Si_2025}. In soft materials, changes in architecture, composition, solvent, or temperature can reshape the effective interaction~\cite{Gao2025Direct,Lindquist2018Inverse,joseph2023design,Ratliff2026Polymer}, altering both the relative depths of its Fourier-space minima and the energetic cost of density modes away from them [Fig.~\ref{fig:hatG}(a)]. It is therefore of great interest to examine how each of these changes affects the stability of QCs when the two characteristic length scales are fixed.

In this Letter, we investigate the stability of dodecagonal (DDQC) and decagonal (DQC) quasicrystals by independently varying the well-depth difference $\Delta$ and barrier height $\delta$ while fixing the minima at $k=1,q$ [Fig.~\ref{fig:hatG}(b)]. By calculating the phase diagrams and examining the contributions of different Fourier modes to the free energy, we show that the relative well depths control the energetic balance between the two preferred scales, while the barrier height in our model governs the energetic cost of density modes away from these scales. The competition between quasiperiodic and periodic order is determined by these effects.

%\textit{Model and methods.}---
We describe the ordered structures by a scalar density field $\phi(\mathbf r)=\phi_0+\delta\phi(\mathbf r)$, where $\phi_0$ is the spatial average and $\delta\phi$ is the density fluctuation. We set $\phi_0=0$ in our numerical calculations. The Landau free energy per unit volume is given by
\begin{equation}
\label{eqn:genericLandauFreeEnergy}
\begin{aligned}
F[\phi]={}&\bbint f_{\mathrm b}\!\left(\phi(\mathbf r)\right)d\mathbf r\\
&+\frac{1}{2}\bbint d\mathbf r\int_{\mathbb R^d}\delta\phi(\mathbf r)\,G(|\mathbf r-\mathbf r'|)\,\delta\phi(\mathbf r')\,d\mathbf r',
\end{aligned}
\end{equation}
where $f_{\mathrm b}(\phi)=-\tau\phi^2/2-\gamma\phi^3/3+\phi^4/4$ is the local free-energy density, $G(r)$ is the real-space representation of the interaction kernel, and $\bbint\equiv\lim_{\Omega\to\mathbb R^d}V(\Omega)^{-1}\int_\Omega$ denotes the spatial average (over one unit cell for periodic states). For fluctuations about a uniform state $\phi_0$, $\Delta F^{(2)}=\frac12\sum_{\mathbf k}\Gamma(k)|\delta\hat\phi_{\mathbf k}|^2$, with $\Gamma(k)=f_{\mathrm b}''(\phi_0)+\hat G(k)$, as derived in Sec.~S1\,A of the Supplemental Material (SM)~\cite{TwoScaleSupplement}. It follows that $\hat G(k)$ selects the preferred wavenumbers and sets the relative quadratic costs of other modes. The amplitudes of the density waves and the relative stability of the various phases also depend on the cubic and quartic couplings between the modes.

As a generic model of systems with two length scales, we construct the interaction kernel by smoothly joining three parabolas,
\begin{equation}
\hat G(k)=\begin{cases}
G_1+a(k-1)^2,&0\le k\le k_L,\\[2pt]
G_p-b(k-p)^2,&k_L<k<k_R,\\[2pt]
G_q+c(k-q)^2,&k\ge k_R.
\end{cases}\label{eq:kernel}
\end{equation}
Here the barrier peak is fixed at $p=(1+q)/2$. The parameter $b$, which controls the downward curvature at the barrier peak, is chosen as $b={(G_p-G_1)}/{(p-1)^2}+{(G_p-G_q)}{(q-p)^2}$. The other parameters, $a,c,k_L,k_R$, are determined by continuity of the kernel and its first derivative at the two junctions (see SM Sec.~S1). Setting the deeper minimum to zero gives $G_1=\max\{-\Delta,0\}$, $G_q=\max\{\Delta,0\}$, and $G_p=\delta>|\Delta|$. The two minima are at $k=1,q$, with $q=2\cos(\pi/12)$ for DDQC and $q=2\cos(\pi/5)$ for DQC.

For the two QCs, we use the projection method to represent the density field as an irrational two-dimensional section of a four-dimensional periodic field~\cite{Jiang2014NumericalMF,Jiang2024SIAMJNA} (SM Sec.~S1). We minimize the free energy by using the Automatically Generating Phase Diagram (AGPD) package~\cite{jiang2022agpd}. 
For each $q$, we consider a set of candidate structures including the QC, the disordered state (DIS), the lamellar (LAM), hexagonal (HEX), and body-centered cubic (BCC) phases~\cite{Alexander1978ShouldAllCrystalsBeBcc}, the double gyroid (DG), and the Frank--Kasper phases A15 and $\sigma$.
We identify ordered phases by the symmetry of their nonzero Fourier coefficients. Superscripts $1$ and $q$ denote the dominant shell of a periodic phase. To compare the free energy per unit volume of two- and three-dimensional structures, we take the two-dimensional structures to be uniform in the third direction. At each sampled point, the state of lowest free-energy density among the candidate structures is designated as the stable phase.

\begin{figure*}[t]
\centering\includegraphics[width=\textwidth]{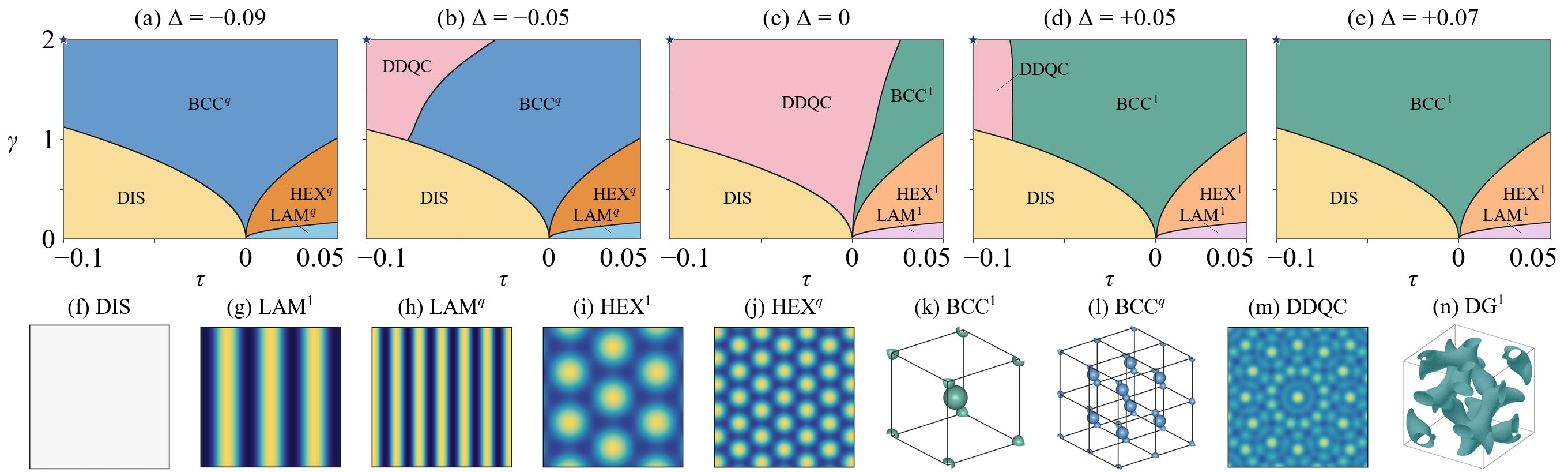}
\caption{Effect of the difference in well depths on the stability of the DDQC. (a)--(e) Phase diagrams at $\delta=50$ for $\Delta=-0.09$, $-0.05$, $0$, $0.05$, and $0.07$. Blue stars mark $(\tau,\gamma)=(-0.10,2.0)$, the cut in Fig.~\ref{fig:ddqc-mechanism}. Black curves guide the eye through phase boundaries located by free-energy comparisons. (f)--(n) Representative real-space structures, including a converged DG$^1$ solution at $\Delta=0$ and $(\tau,\gamma)=(0.02,0.5)$ in (n).}\label{fig:ddqc-phase}
\end{figure*}

%\textit{Unequal well depths.}---
We first consider the effect of the difference in well depths ($\Delta$) at a relatively high barrier ($\delta=50$) by examining the phase diagrams in the $(\tau,\gamma)$ plane for several values of $\Delta$ (Figure~\ref{fig:ddqc-phase}). The region of stability of the DDQC is the largest when the wells are equally deep ($\Delta=0$) [panel (c)] and contracts as either well is raised relative to the other. The periodic phases replacing the DDQC are those associated with the deeper well, namely, BCC$^q$ and HEX$^q$ for $\Delta<0$, and phases dominated by the $k=1$ shell for $\Delta>0$. Similar behavior is observed for DQC (SM Fig.~S3), although the DQC occupies a narrower range of $\Delta$ than the DDQC.

\begin{figure*}[t]
\centering\includegraphics[width=0.85\textwidth]{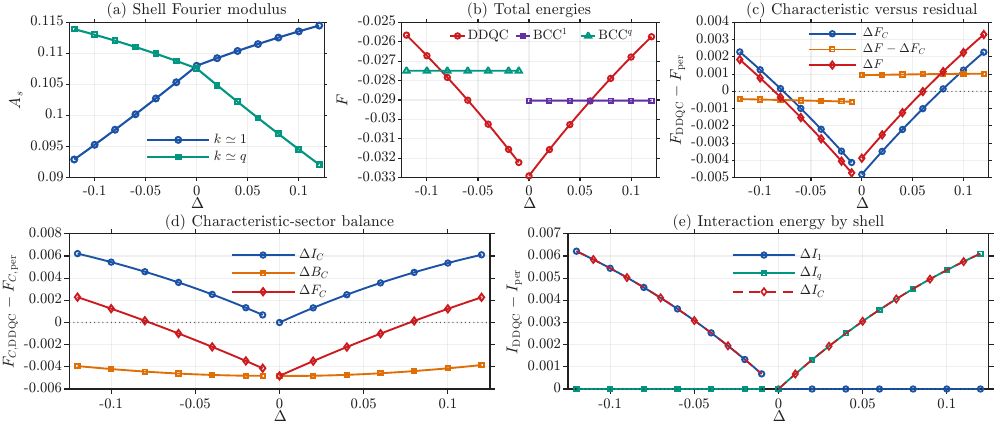}
\caption{Effect of unequal well depths on the competition between DDQC and BCC at $\delta=50$, $(\tau,\gamma)=(-0.1,2)$. (a) Maximum DDQC Fourier amplitude in each preferred shell, $A_s=\max_{|k-s|\leq0.05}|\hat{\phi}_{\mathbf{k}}|$, with $s=1,q$. Panels (b)--(e) use the BCC branch with lower total free energy (BCC$^1$ or BCC$^q$) at each $\Delta$. (b) Total free energies of DDQC and the BCC reference. (c) DDQC-minus-BCC free-energy difference, split into the preferred-shell part $\Delta F_C$ and the remainder $\Delta F-\Delta F_C=\Delta F_R+\Delta B_{CR}$. (d) $\Delta F_C=\Delta I_C+\Delta B_C$: interaction cost and local-energy gain. (e) DDQC-minus-BCC interaction energies $\Delta I_1$ and $\Delta I_q$ and their sum $\Delta I_C$. For each phase, $I_s=\frac12\sum_{|k-s|\leq0.05}\hat G(k)|\hat\phi_{\mathbf k}|^2$.}\label{fig:ddqc-mechanism}
\end{figure*}

The sensitivity of both QCs to unequal well depths can be understood from the geometry of their resonant triads. For the DDQC, the sum of two unit wave vectors making an angle of $30^\circ$ is a wave vector of magnitude $2\cos(\pi/12)=q$. For the DQC, the corresponding angle and magnitude are $72^\circ$ and $2\cos(\pi/5)$, respectively. These resonant triads therefore require density waves on both shells. In contrast, the fundamental Fourier modes of the BCC and HEX phases lie on a single shell and can therefore be concentrated near the deeper minimum.  Figure~\ref{fig:ddqc-mechanism} shows the variation of the Fourier amplitudes and free energies with $\Delta$ at $(\tau,\gamma)=(-0.1,2)$. Varying $\Delta$ at these fixed parameters crosses both boundaries of the DDQC stability region. As one well is raised, the relative amplitude of the DDQC modes on the deeper shell increases. However, the amplitudes on both shells remain nonzero at the phase transition [panel (a)]. On this cut, BCC$^q$ replaces the DDQC at the negative-$\Delta$ boundary of its stability region and BCC$^1$ at the positive-$\Delta$ boundary. In each BCC phase, the fundamental Fourier modes are concentrated near the deeper minimum, and the free energy varies little along the branch, whereas the DDQC free energy rises as either well is raised because both shells remain occupied [panel (b)].

To determine how the two preferred shells contribute to the DDQC--BCC free-energy difference, we write $\phi=\phi_C+\phi_R$, where $\phi_C$ contains the modes near the two preferred wavenumbers and $\phi_R$ contains the remaining modes. We express the free energy as the sum of an interaction term $I=\frac12\sum_{\mathbf k}\hat G(k)|\hat\phi_{\mathbf k}|^2$ and a local term $B=B_2+B_3+B_4$, with quadratic, cubic, and quartic contributions, respectively. Substituting $\phi=\phi_C+\phi_R$ gives,
\begin{equation}
F=F_C+F_R+B_{CR},\qquad F_\alpha=I_\alpha+B_\alpha,\quad \alpha\in\{C,R\}.
\label{eq:interaction-bulk}
\end{equation}
Here $I_\alpha\equiv I[\phi_\alpha]$ and $B_\alpha\equiv B[\phi_\alpha]$.
$B_{CR}\equiv B[\phi]-B_C-B_R$ collects cubic and quartic couplings between $C$ and $R$. With $\Delta X\equiv X_{\rm QC}-X_{\rm per}$, $\Delta F<0$ favors the QC. The preferred-shell contribution $\Delta F_C$ accounts for most of the variation in $\Delta F$ [Fig.~\ref{fig:ddqc-mechanism}(c)]. Because the DDQC retains substantial amplitudes on both shells while the competing BCC phase concentrates its fundamental modes near the deeper minimum, raising either well increases $\Delta I_C$. The favorable local contribution $\Delta B_C$ offsets only part of this cost [panels (d),(e)]. The two zeros of $\Delta F_C$ lie nearly symmetrically about $\Delta=0$. The remaining modes and their couplings to the preferred shells shift the negative crossing away from zero and the positive crossing toward zero, making the DDQC stability window asymmetric. The absolute energies shown in SM Fig.~S2 confirm this decomposition, and SM Figs.~S4 and S5 show that the preferred shells also dominate the response of DQC to unequal well depths. Thus, the same geometrical requirement that allows the two shells to stabilize a QC also makes its stability sensitive to the difference in well depths.

\begin{figure*}[t]
\centering\includegraphics[width=\textwidth]{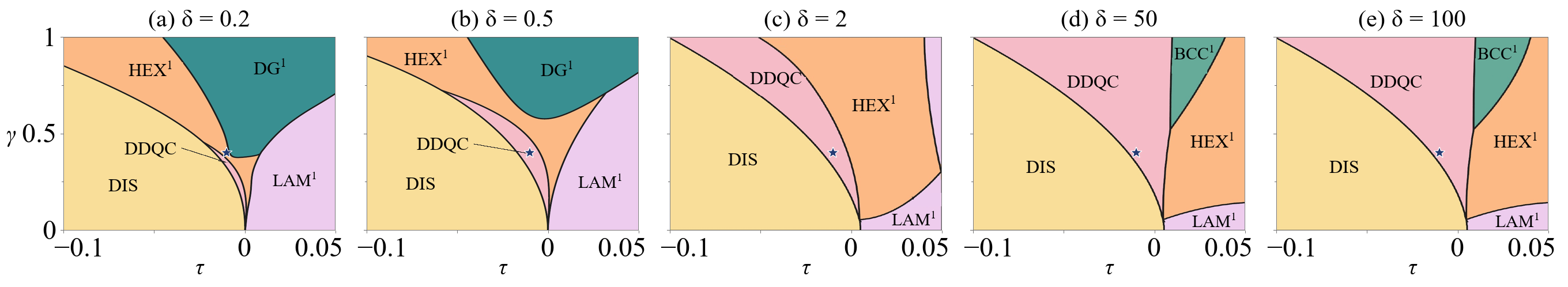}
\caption{Effect of the barrier height on the stability of the DDQC for wells of equal depth. (a)--(e) Phase diagrams at $\delta=0.2$, $0.5$, $2$, $50$, and $100$. Blue stars mark $(\tau,\gamma)=(-0.01,0.4)$, the cut in Fig.~\ref{fig:compact-barrier}.}\label{fig:ddqc-barrier}
\end{figure*}

\begin{figure*}[t]
\centering\includegraphics[width=0.90\textwidth]{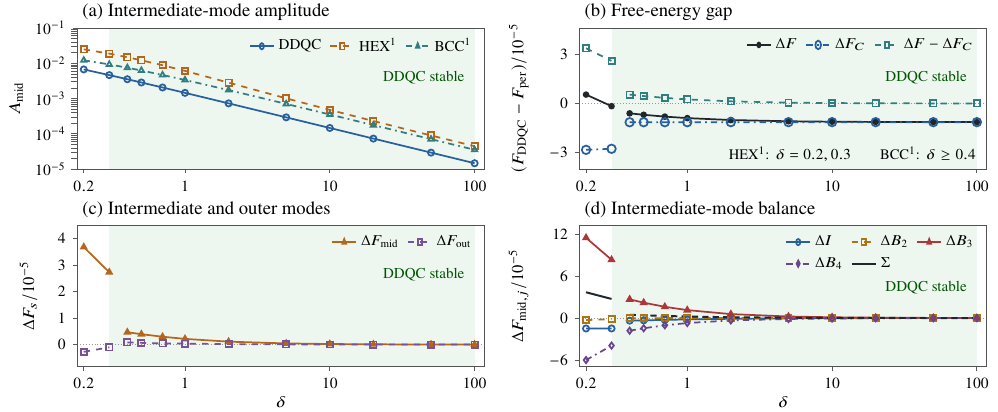}
\caption{Mode amplitudes and free-energy competition at equal well depths at $(\tau,\gamma)=(-0.01,0.4)$. (a) Intermediate-mode norm \(A_{\rm mid}\). (b) DDQC-minus-periodic gap $\Delta F$, preferred-shell contribution $\Delta F_C$, and remainder. (c) Intermediate- and outer-mode contributions to that remainder. (d) Interaction, quadratic, cubic, and quartic contributions to $\Delta F_{\rm mid}$ and their sum. The breaks in (b)--(d) indicate the change in the reference phase from HEX$^1$ to BCC$^1$. Green shading marks the sampled stability range of DDQC.}\label{fig:compact-barrier}
\end{figure*}

%\textit{Barrier height.}---
We next consider the effect of the barrier height ($\delta$) for wells of equal depth ($\Delta=0$). Of particular interest is whether the contributions from modes outside the two preferred shells can reverse the relative stability of the phases inferred from the preferred shells alone. The DDQC occupies a narrow band between DIS and HEX$^1$ at the lowest barrier studied, $\delta=0.2$ in model units [Fig.~\ref{fig:ddqc-barrier}(a)]. This region broadens as the barrier rises, with little change between $\delta=50$ and $100$ [Fig.~\ref{fig:ddqc-barrier}(d),(e)]. The DQC stability region exhibits similar behavior (SM Fig.~S9).

In our model, raising the barrier steepens both wells and increases the quadratic energy cost of a density mode of given amplitude away from the two preferred wavenumbers. To illustrate this effect, we examine the intermediate-mode norm \mbox{$A_{\rm mid}=(\sum_{1.05<|\mathbf k|<q-0.05}|\hat\phi_{\mathbf k}|^2)^{1/2}$}. At $(\tau,\gamma)=(-0.01,0.4)$, this norm decreases with increasing barrier height for DDQC, HEX$^1$, and BCC$^1$ [Fig.~\ref{fig:compact-barrier}(a)]. This cut captures the transition from HEX$^1$ to the DDQC as the barrier height increases. The outer-mode norm ($0<k<0.95$ or $k>q+0.05$) also decreases [SM Fig.~S8(b)]. To examine the relative importance of these two groups of modes, we write the free-energy difference as,
\begin{equation}
\Delta F=\Delta F_C+\Delta F_{\rm mid}+\Delta F_{\rm out}.
\end{equation}
Starting with the optimized field for each phase, we first remove the intermediate modes while keeping the optimized reciprocal basis and the other Fourier coefficients fixed. The resulting change in free energy defines $F_{\rm mid}=F[\phi]-F[\phi_{\neg\mathrm{mid}}]$. We then remove the outer modes to obtain $F_{\rm out}=F[\phi_{\neg\mathrm{mid}}]-F_C$. All couplings involving intermediate modes enter $F_{\rm mid}$.

At $\delta=0.2$, the two preferred shells favor the DDQC, yet HEX$^1$ has a lower total free energy [Fig.~\ref{fig:compact-barrier}(b)]. This reversal arises primarily from the contribution of intermediate modes [Fig.~\ref{fig:compact-barrier}(c)]. The strongest intermediate peak of HEX$^1$ lies near $\sqrt3$, while the DDQC exhibits peaks near $\sqrt3$ and $\sqrt2$ (SM Fig.~S6). Modes at these radii can form resonant triads with two unit wave vectors separated by $60^\circ$ and $90^\circ$, respectively. The resulting cubic couplings favor HEX$^1$, and the quartic term only partially offsets this energy gain [Fig.~\ref{fig:compact-barrier}(d)]. In contrast, the cubic and quartic contributions of the remaining outer modes nearly cancel, leaving a slight free-energy advantage for the DDQC (SM Fig.~S8).

At the same low barrier, cubic couplings to modes beyond the outer minimum favor BCC$^1$ over DQC. Both HEX$^1$ and BCC$^1$ exhibit a strong harmonic at $\sqrt3$ times their optimized fundamental wavenumber. This harmonic lies between the two minima for HEX$^1$ in the DDQC system and beyond the outer minimum for BCC$^1$ in the DQC system. Although the intermediate peak of BCC$^1$ is stronger than its high-wavenumber harmonic, the cubic free-energy gain associated with the intermediate band is nearly canceled by the quartic cost (SM Sec.~S4\,B). The preferred shells and intermediate modes together favor DQC. In single-band tests with the reciprocal basis and retained Fourier coefficients fixed, only removal of the high-wavenumber modes reverses the BCC$^1$ advantage (SM Table~S3).

The amplitudes of the intermediate modes decrease when the barrier height is increased. Consequently, the free-energy gain of HEX$^1$ due to the cubic couplings decreases and the DDQC becomes more stable than HEX$^1$. BCC$^1$ then replaces HEX$^1$ as the lowest-energy periodic competitor to DDQC. Suppression of high-wavenumber modes likewise shifts the balance from BCC$^1$ to DQC. At high barriers, the preferred-shell amplitudes level off, and the cubic free-energy advantage of DDQC over BCC$^1$ outweighs its quartic penalty [SM Fig.~S8(a),(d)]. For both QCs, the full gap $\Delta F$ approaches the preferred-shell gap $\Delta F_C$ [Fig.~\ref{fig:compact-barrier}(b),(c) and SM Sec.~S4\,B].

%\textit{Conclusion.}---
In summary, we show that the overall shape of the effective interaction governs the stability of dodecagonal and decagonal QCs even when the two characteristic length scales are fixed. It does so by controlling the energy cost of density waves across a range of wavenumbers. Unequal well depths penalize QCs because their resonant triads require both preferred shells, whereas periodic crystals can concentrate their fundamental modes on the deeper shell. At equal well depths, cubic couplings to higher harmonics can favor periodic order at low barriers. Raising the barrier suppresses these harmonics, weakens the free-energy advantage of competing crystals, and broadens the stability regions of both QCs. At high barriers, the two preferred shells dominate the free-energy balance.

These results suggest an extension of the two-length-scale design principle. For the three-parabola kernels and candidate phases studied here, quasiperiodic order is favored by (i) two minima whose wavenumber ratio matches the resonant geometry of the target QC, (ii) nearly equal well depths, and (iii) a relatively high barrier between the minima. At equal depths, increasing $\delta$ in our model steepens both wells and raises the energy cost of modes between the minima and beyond the outer minimum. Mode-resolved free-energy analysis provides a quantitative basis for identifying the interaction profiles that favor quasiperiodic order. These design principles can guide the choice of molecular architecture and composition in systems such as block copolymers, colloids, and soft particles.

\bibliography{ref}
\end{document}

\raggedbottom
\setcounter{secnumdepth}{3}
\begin{center}
{\large\bfseries Supplemental Material for ``Stability of Quasicrystals in Systems with Two Length Scales''\par}
\vspace{0.8em}
Xin Wang$^{1}$, An-Chang Shi$^{2,*}$, and Kai Jiang$^{3,*}$\\[0.4em]
$^{1}$\textit{School of Mathematics, Xi'an University of Technology, Xi'an, Shaanxi 710048, China}\\
$^{2}$\textit{Department of Physics and Astronomy, McMaster University, Hamilton, Ontario L8S 4M1, Canada}\\
$^{3}$\textit{Wuhan Institute for Math \& AI, Wuhan University, Wuhan, Hubei 430072, China}\\[0.4em]
$^{*}$Corresponding authors: shi@mcmaster.ca, kaijiang@whu.edu.cn
\end{center}

Sections~\ref{ssec:numerics} and \ref{ssec:analysis-accuracy} specify the model, the candidate structures, and the numerical comparisons. Section~\ref{ssec:well-depth-imbalance} varies the relative well depths at fixed barrier height. Section~\ref{ssec:bar} varies the barrier at equal well depths. It examines phase competition for DDQC and DQC in turn, then derives and tests their common high-barrier scaling. Section~\ref{ssec:fourier-convergence} tests the Fourier convergence of the free-energy comparisons along both cuts. Section~\ref{ssec:periodic-competitors} compares the Fourier modes that distinguish the periodic competitors.

\section{Interaction kernel and candidate structures}\label{ssec:numerics}\label{ssec:pm}
\subsection{Quadratic energy cost and length-scale selection}\label{ssec:quadratic-kernel}
The Landau free energy in main-text Eq.~(1) contains a local term $f_{\rm b}(\phi)$ and a quadratic interaction with translationally invariant kernel $G(|\mathbf r-\mathbf r'|)$. To determine the cost of a small fluctuation, write
\begin{equation}
\phi(\mathbf r)=\phi_0+\delta\phi(\mathbf r),\qquad
\bbint\delta\phi(\mathbf r)\,d\mathbf r=0,
\end{equation}
where $\phi_0$ is a homogeneous reference state and $\bbint$ is the spatial average defined in the main text. Expanding the free energy per unit volume to second order gives
\begin{equation}
\begin{aligned}
\Delta F^{(2)}={}&\frac{f_{\rm b}''(\phi_0)}{2}
\bbint[\delta\phi(\mathbf r)]^2\,d\mathbf r\\
&+\frac12\bbint d\mathbf r\int_{\mathbb R^d}d\mathbf r'\,
\delta\phi(\mathbf r)G(|\mathbf r-\mathbf r'|)\delta\phi(\mathbf r').
\end{aligned}
\label{eq:real-space-quadratic}
\end{equation}
The constant term belongs to the homogeneous-state free energy. The linear term vanishes because the fluctuation has zero mean and the interaction is translationally invariant.

Using $\delta\phi(\mathbf r)=\sum_{\mathbf k\ne0}\delta\hat\phi_{\mathbf k}e^{i\mathbf k\cdot\mathbf r}$ and the convolution theorem, the two quadratic terms become diagonal in Fourier space:
\begin{equation}
\Delta F^{(2)}=\frac12\sum_{\mathbf k\ne0}\Gamma(k)
|\delta\hat\phi_{\mathbf k}|^2,\qquad
\Gamma(k)=f_{\rm b}''(\phi_0)+\hat G(k),
\label{eq:quadratic-mode-cost}
\end{equation}
where $k=|\mathbf k|$ and $\hat G(k)$ is the Fourier multiplier of the quadratic interaction. For the three-parabola kernel of main-text Eq.~(2), $\hat G(k)$ grows quadratically at large $k$, and $G(r)$ denotes its inverse Fourier transform in the distributional sense. Thus $\Gamma(k)$ is the quadratic cost of a mode at wave number $k$, with its wave-number dependence set by $\hat G(k)$. For $f_{\rm b}(\phi)=-\tau\phi^2/2-\gamma\phi^3/3+\phi^4/4$,
\begin{equation}
\Gamma(k)=-\tau-2\gamma\phi_0+3\phi_0^2+\hat G(k).
\end{equation}
Because the local contribution is independent of $k$, minima of $\Gamma(k)$ coincide with those of $\hat G(k)$. A constant kernel does not select a finite wavelength; a minimum at nonzero $k_c$ selects the candidate scale $2\pi/k_c$. Two minima at $1$ and $q$ provide two candidate scales, while nonlinear couplings and full free-energy minimization determine the Fourier coefficients and the stable structure.

\subsection{Three-parabola kernel}
The three-parabola kernel in main-text Eq.~(2) lets us vary the shape of the effective interaction while keeping both preferred wave numbers fixed.  Let $G_1=\hat G(1)$, $G_p=\hat G(p)$, and $G_q=\hat G(q)$, where $1<p<q$ and $G_p>\max\{G_1,G_q\}$.  The downward curvature is chosen reproducibly as
\begin{equation}
b=\frac{G_p-G_1}{(p-1)^2}+\frac{G_p-G_q}{(q-p)^2},
\end{equation}
Each term defining $b$ is positive, and their sum satisfies
\[
b>\frac{G_p-G_1}{(p-1)^2},\qquad
b>\frac{G_p-G_q}{(q-p)^2}.
\]
The remaining curvatures and join locations are
\begin{equation}
\begin{gathered}
a=\frac{(G_p-G_1)b}{b(p-1)^2-(G_p-G_1)},\qquad
c=\frac{(G_p-G_q)b}{b(q-p)^2-(G_p-G_q)},\\
k_L=\frac{a+bp}{a+b},\qquad k_R=\frac{bp+cq}{b+c}.
\end{gathered}
\end{equation}
The two inequalities above make the denominators in $a$ and $c$ positive, so $a,c>0$.  The join formulas can be written as
\[
k_L=\frac{a\cdot1+bp}{a+b},\qquad
k_R=\frac{bp+cq}{b+c}.
\]
Thus $k_L$ and $k_R$ are strict convex combinations of $1,p$ and $p,q$, respectively, and therefore
$1<k_L<p<k_R<q$.  The formulas also make both the value and first derivative continuous at the joins.  On the three retained intervals,
\[
\hat G'(k)=
\begin{cases}
2a(k-1),&0\le k\le k_L,\\[2pt]
-2b(k-p),&k_L<k<k_R,\\[2pt]
2c(k-q),&k\ge k_R.
\end{cases}
\]
At $k_L$, the derivatives on both sides are positive; at $k_R$, they are both negative.  Hence neither join is a stationary point.  The only zeros of $\hat G'(k)$ are therefore $k=1,p,q$.  Because the outer parabolas open upward and the middle parabola opens downward, $k=1$ and $k=q$ are minima, while $k=p$ is the local maximum between the two minima.  Finally, $\hat G'(0)=-2a<0$, so the boundary $k=0$ is not a one-sided minimum.  No additional minimum selects a third preferred wave number.

We set $p=(1+q)/2$ and normalize the deeper well to zero.  With $\Delta=G_q-G_1$ and $\delta=\hat G(p)-\min\{\hat G(1),\hat G(q)\}$,
\begin{equation}
G_1=\max\{-\Delta,0\},\qquad G_q=\max\{\Delta,0\},\qquad G_p=\delta,
\end{equation}
where $\delta>|\Delta|$. Thus every scanned pair $(\Delta,\delta)$ maps uniquely to one complete interaction-kernel profile.

\begin{figure}[!htbp]
\centering\includegraphics[width=\textwidth]{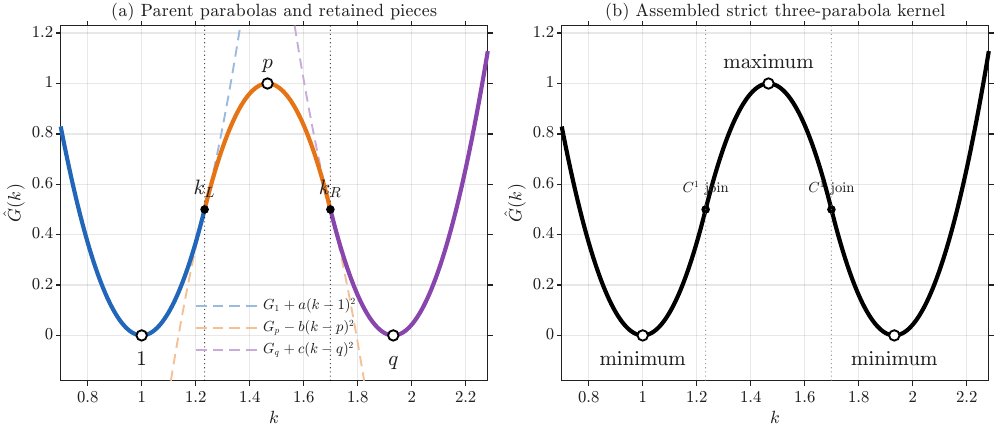}
\caption{Construction of the three-parabola interaction kernel, illustrated for equal normalized well depths. (a) The three parent parabolas are shown by their full dashed continuations, while the colored solid portions are the retained intervals. Filled circles mark the tangent joins $k_L$ and $k_R$; open circles mark the prescribed extrema at $1,p,q$. (b) Their assembled profile has exactly two minima and one intervening maximum. The formulas above give the curvatures and join locations for the prescribed extrema.}\label{fig:three-parabola-construction}
\end{figure}

Figure~\ref{fig:three-parabola-construction} shows the retained segments of the three parabolas and the resulting kernel for equal well depths.

\subsection{Fourier representation and candidate minimization}
For each wave-number ratio, we compare the corresponding QC and the uniform state (DIS) with LAM, HEX, BCC, DG, A15, and $\sigma$ periodic candidates. The initial phase maps use a spacing of $0.01$ in $\tau$ and $0.1$ in $\gamma$ for equal well depths or $0.2$ in $\gamma$ for unequal depths. Where neighboring points favor different phases, we refine selected intervals by comparing energies at up to four successive midpoints. We stop bisecting an interval if a third phase intervenes. Smooth curves guide the eye between sampled points.

We initialize each candidate with its characteristic Fourier modes or, for $\sigma$, a stored real-space density. The standard QC seed has a real coefficient of $0.058$ on each of the 12 (DDQC) or 10 (DQC) symmetry-related wave vectors per shell and zero elsewhere. We seed LAM, HEX, and BCC separately at $1$ and $q$. In the initial DQC scans at $\Delta\ne0$, we seed these periodic phases only at the deeper minimum. We test DG, A15, and $\sigma$ at selected points. The phase maps compare the branches recovered at each point.

We use the projection method of Jiang and Zhang~\cite{Jiang2014NumericalMF} to represent DDQC and DQC. The two-dimensional density is a section of a four-dimensional periodic function $\Phi$~\cite{Jiang2024SIAMJNA},
\begin{equation}
\phi(\mathbf r)=\Phi(\mathbf P^T\mathbf r)
=\sum_{\mathbf h\in\mathbb Z^4}\hat\Phi_{\mathbf h}
e^{i(\mathbf P\mathbf B\mathbf h)\cdot\mathbf r}.
\end{equation}
Here $\mathbf r\in\mathbb R^2$, $\mathbf P\in\mathbb R^{2\times4}$, $\mathbf h$ is an integer reciprocal index, and $\mathbf B$ is the four-dimensional reciprocal cell. Column $j$ of $\mathbf P$ is $(\cos\theta_j,\sin\theta_j)^T$, with $\theta_j=(j-1)\pi/6$ for DDQC and $(j-1)\pi/5$ for DQC. Thus the physical wave vectors are $\mathbf k=\mathbf P\mathbf B\mathbf h$, and the corresponding Fourier coefficients satisfy $\hat\phi_{\mathbf k}=\hat\Phi_{\mathbf h}$. Periodic candidates use the corresponding identity projection. We minimize the discretized free energy with AGPD~\cite{jiang2022agpd}, fixing the mean density by setting $\hat\phi_{\mathbf 0}=0$.
Throughout, $\hat\phi_{\mathbf k}$ denotes a Fourier coefficient and $|\hat\phi_{\mathbf k}|$ its magnitude. For the energy cuts and selected phase-map checks, we relax the common reciprocal scale $s$ in $\mathbf B=s\mathbf I_4$ at fixed rotational symmetry. Starting at $s=1$, we alternate field minimization with a search for a zero of $\partial F/\partial s$ at fixed coefficients, bracketing the root in the direction of decreasing energy. The default scale criterion is $|\partial F/\partial s|\leq10^{-11}$ or a root bracketed to machine precision. Periodic phases relax their independent cell parameters.

On the phase maps, scale checks focus on points where the initial scan favors a QC and on neighboring points. When available, we use archived fields or converged solutions at nearby parameters as additional initial fields. We also try larger seed amplitudes in selected cases. Mode removal keeps the optimized cell and retained coefficients fixed.

\section{Fourier-mode analysis and numerical accuracy}\label{ssec:analysis-accuracy}
We assign phases by comparing the minimized free energies of converged fields. To identify which Fourier modes account for an energy difference, we reconstruct fields at fixed coefficients and cell. Section~\ref{ssec:fourier-convergence} checks the convergence of these comparisons with Fourier resolution.

\subsection{Mode groups and fixed-coefficient energy accounting}\label{ssec:mode-accounting}
For all Fourier-mode diagnostics, the two characteristic-shell windows satisfy $|k-1|\leq0.05$ or $|k-q|\leq0.05$. Let $C$ contain the modes in these windows and $R$ all remaining nonzero modes. The density fields $\phi_C$ and $\phi_R$ are reconstructed from the corresponding Fourier coefficients of the complete state, with energies $F_C=F[\phi_C]$ and $F_R=F[\phi_R]$. This partition is used only for the energy analysis and gives
\begin{equation}
F=F_C+F_R+B_{CR},\qquad
B_{CR}=B[\phi]-B[\phi_C]-B[\phi_R].
\end{equation}
The interaction term is diagonal and additive in Fourier space, whereas the cubic and quartic terms include couplings between the two sets of modes. Here $B=B_2+B_3+B_4$, with $B_2=-\tau\langle\phi^2\rangle/2$, $B_3=-\gamma\langle\phi^3\rangle/3$, and $B_4=\langle\phi^4\rangle/4$.

For the barrier analysis, split the noncharacteristic modes into $L$ ($0<k<0.95$), $M$ ($1.05<k<q-0.05$), and $H$ ($k>q+0.05$). The intermediate modes are $M$, and the outer modes are $L\cup H$. Write $F_j[X]$ for energy term $j$ evaluated after retaining only the modes in $X$, at the optimized cell and Fourier coefficients of the complete state. The sequential removal contributions are
\begin{align}
F_{j,\rm mid}&=F_j[C+L+M+H]-F_j[C+L+H],\nonumber\\
F_{j,\rm out}&=F_j[C+L+H]-F_j[C].
\label{eq:sequential-mode-accounting}
\end{align}
Thus $F_j=F_{j,C}+F_{j,\rm mid}+F_{j,\rm out}$ for $j\in\{I,B_2,B_3,B_4,F\}$. Every coupling involving an intermediate mode enters $F_{j,\rm mid}$, including couplings to outer modes. This convention makes the intermediate and outer contributions additive.

Within the retained outer sector, the long-wavelength, high-wave-number, and mixed contributions are
\begin{align}
F_L&=F[C+L]-F[C],\qquad F_H=F[C+H]-F[C],\nonumber\\
F_{LH}&=F[C+L+H]-F[C+L]-F[C+H]+F[C],
\label{eq:outer-mode-accounting}
\end{align}
so that $F_{\rm out}=F_L+F_H+F_{LH}$. The same definitions apply term by term. Direct removal from the complete field, such as $F[\phi]-F[\phi_{-H}]$, also removes couplings to any intermediate modes present. We specify the retained groups for each comparison. All energies of reconstructed fields and all removal contributions use the coefficients and cell of the complete state without reoptimization. Complete-state phase assignments use the minimized energies. In comparisons below, $\Delta F$ denotes QC minus the stated periodic reference, so negative values favor the QC. The parameter $\Delta$ continues to denote the kernel well-depth difference.

\subsection{Fourier coefficient norms and quadratic energies}\label{ssec:barrier-count-cost}
The noncharacteristic modes comprise the intermediate group $M$ and the outer group $L\cup H$. For either group $X=M$ or $X=L\cup H$, define the sum of squared Fourier coefficient magnitudes $P_X$, the coefficient norm $A_X=\sqrt{P_X}$, and the quadratic energy terms by
\begin{equation}
\begin{aligned}
P_X&=\sum_{\mathbf k\in X}|\hat\phi_{\mathbf k}|^2=A_X^2,\\
I_X&=\tfrac12\sum_{\mathbf k\in X}\hat G(k)|\hat\phi_{\mathbf k}|^2,\qquad
B_{2,X}=-\tau P_X/2.
\end{aligned}
\end{equation}
We use the subscripts $\mathrm{mid}$ and $\mathrm{out}$ for these two groups, respectively. Since both quadratic terms are diagonal in Fourier space, the total noncharacteristic quantities satisfy $A_R^2=P_{\rm mid}+P_{\rm out}$, $I_R=I_{\rm mid}+I_{\rm out}$, and $B_{2,R}=B_{2,\rm mid}+B_{2,\rm out}$. A single peak measures the amplitude of one density wave. Its symmetry-related partners all contribute to $P_X$, and $\hat G(k)$ weights each contribution to $I_X$. The change in free energy on removing $X$ also includes the cubic and quartic couplings involving that group. We compare all three quantities to determine which modes affect phase competition.

\subsection{Resolution and acceptance criteria}
Table~\ref{tab:calculation-resolutions} lists the Fourier resolutions by structure. The additional refinements and the separate well-depth cut are described below. Table~\ref{tab:acceptance-criteria} summarizes the convergence and structural checks. A converged field must satisfy both the field-gradient and successive-energy-change criteria. We compare the finite energies of accepted states with $F_{\rm DIS}=0$. A run that fails to converge, decays to DIS, or loses the target symmetry supplies no energy for that ordered branch. Such a run leaves the existence of the branch unresolved.

\begin{table}[!htbp]
\caption{Fourier discretization of the candidate structures. }\label{tab:calculation-resolutions}
\centering\small
\setlength{\tabcolsep}{4pt}
\renewcommand{\arraystretch}{1.12}
\begin{tabular}{@{}lcccccccc@{}}
\toprule
Structure & DDQC & DQC & LAM & HEX & BCC & DG & A15 & $\sigma$\\
\midrule
Fourier resolution & $24^4$ & $24^4$ & $64^2$ & $64^2$ & $64^3$ & $96^3$ & $64^3$ & $256\times256\times128$\\
\bottomrule
\end{tabular}
\end{table}

Boundary refinements use $96^2$ for LAM and HEX and $96^3$ for BCC and DG. Additional checks use $32^4$ for DQC and $128^3$ for DG. The separate DQC well-depth cut in Figs.~\ref{fig:DQCCurrentDeltaEnergy} and \ref{fig:dqc-depth-components} uses $16^4$ for DQC and refines BCC from $40^3$ to $48^3$.

\begin{table}[!htbp]
\caption{Acceptance criteria for the phase scans and refined states. The tighter tolerances and multi-resolution comparisons used for the Fourier-truncation tests are given in Sec.~\ref{ssec:fourier-convergence}.}\label{tab:acceptance-criteria}
\centering\small
\setlength{\tabcolsep}{5pt}
\renewcommand{\arraystretch}{1.12}
\begin{tabular}{@{}p{0.20\textwidth}p{0.44\textwidth}p{0.30\textwidth}@{}}
\toprule
\raggedright Applies to & \raggedright Quantity or check & \raggedright Acceptance condition\tabularnewline
\midrule
\raggedright All fields & \raggedright Largest absolute Fourier component of the constrained free-energy gradient & \raggedright $\leq10^{-8}$\tabularnewline
\raggedright All fields & \raggedright Absolute energy change between successive iterations & \raggedright $<10^{-15}$\tabularnewline
\raggedright Refined periodic states & \raggedright Largest absolute derivative with respect to independent log cell parameters & \raggedright $\leq10^{-8}$\tabularnewline
\raggedright QC states & \raggedright Relative spread of Fourier coefficient magnitudes for symmetry-related principal modes on each shell & \raggedright $\leq5\%$\tabularnewline
\raggedright Periodic states & \raggedright Fourier symmetry and characteristic scale & \raggedright Pass symmetry check and identify dominant shell\tabularnewline
\bottomrule
\end{tabular}
\end{table}

\FloatBarrier
\section{Well-depth imbalance}\label{ssec:well-depth-imbalance}
At $\delta=50$ we vary $\Delta=G_q-G_1$ to determine how far the two well depths can separate before a periodic phase has lower free energy. For each wave-number ratio we first locate the QC stability window, then compare the energy terms along a cut through that window.
\subsection{DDQC stability window and energy components}\label{ssec:ddqc-unequal-checks}
The DDQC region in the $(\tau,\gamma)$ plane contracts as the well-depth difference grows in magnitude [main-text Fig.~2]. Additional phase maps show that DDQC persists to larger $|\Delta|$ when the deeper well is at $k=q$ ($\Delta<0$) than when it is at $k=1$ ($\Delta>0$). To understand this asymmetry, we compare the free energies along a fixed cut through the maps.

\begin{figure}[!htbp]
\centering\includegraphics[width=0.83\textwidth]{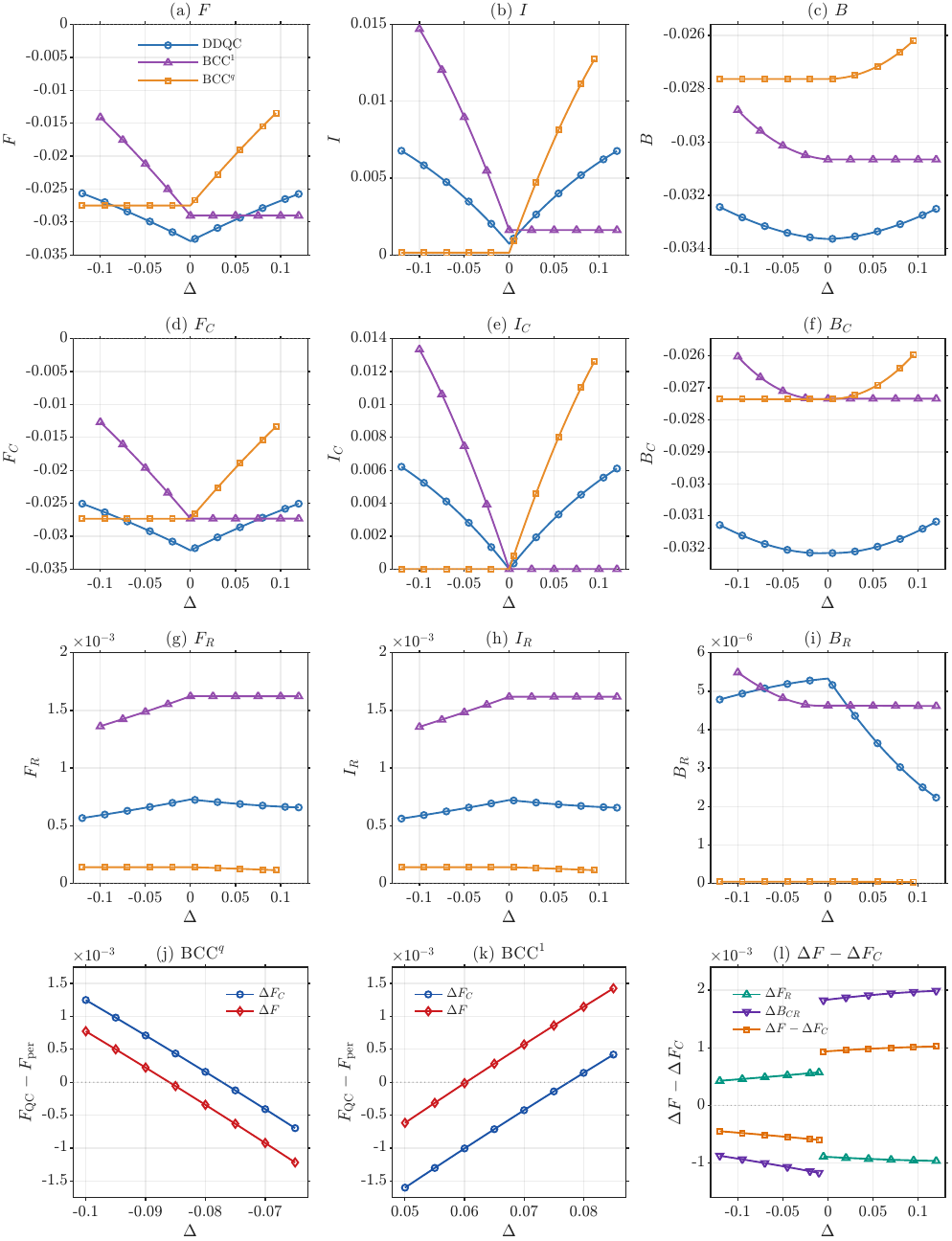}
\caption{DDQC at $\delta=50$, $(\tau,\gamma)=(-0.1,2)$. (a)--(i) Absolute energies $F$, $I$, and $B$ for $\phi$, $\phi_C$, and $\phi_R$ (rows). Uniform BCC states are omitted. (j),(k) DDQC-minus-BCC gaps near the crossings in main-text Fig.~3(c) for $C$ at fixed coefficients and cell (blue circles) and the full fields (red diamonds). (l) Correction to $\Delta F_C$ and its components. The reference changes from BCC$^q$ to BCC$^1$ between $\Delta=-0.010$ and $-0.005$.}\label{fig:ddqc-depth-components}
\end{figure}

At $(\tau,\gamma)=(-0.1,2)$, the zeros of $\Delta F_C$ lie at nearly equal $|\Delta|$ [Fig.~\ref{fig:ddqc-depth-components}(j),(k)]. In the correction $\Delta F-\Delta F_C=\Delta F_R+\Delta B_{CR}$, the mixed term opposes and outweighs $\Delta F_R$ [panel~(l)]. It lowers the gap near the negative crossing and raises it near the positive one, extending the DDQC window farther on the negative side.

\FloatBarrier
\subsection{DQC stability window and energy components}\label{ssec:dqc-current-delta}
\begin{figure}[!htbp]
\centering\includegraphics[width=\textwidth]{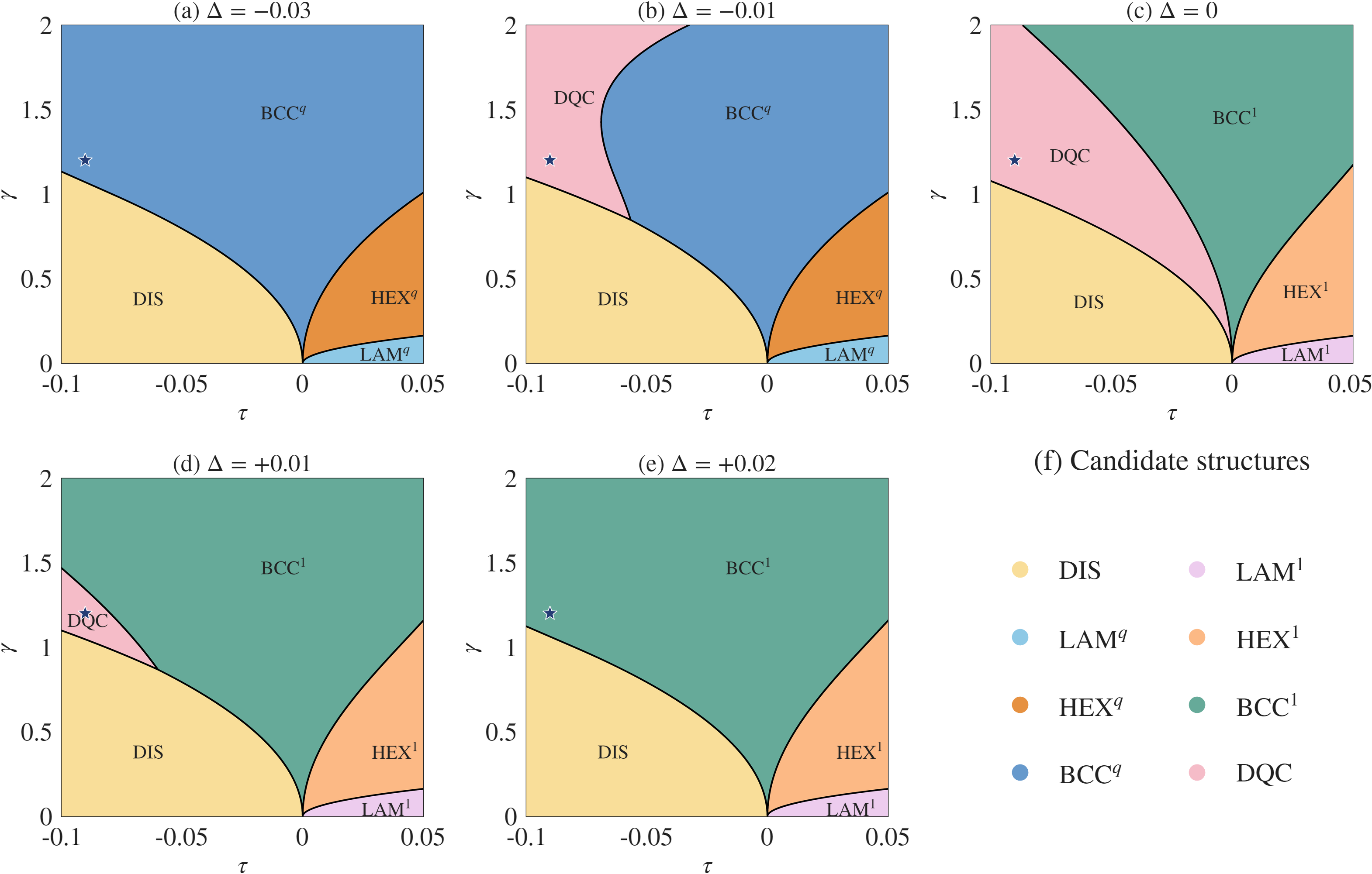}
\caption{DQC phase diagrams in the $\tau$--$\gamma$ plane at $\delta=50$ for $\Delta=-0.03,-0.01,0,+0.01,+0.02$. Each region identifies the lowest free energy among the branches recovered there. Smooth curves indicate the sampled boundaries. Blue stars mark $(\tau,\gamma)=(-0.09,1.20)$, the cut in Figs.~\ref{fig:DQCCurrentDeltaEnergy} and~\ref{fig:dqc-depth-components}. Superscripts identify the dominant Fourier shell.}\label{fig:DQCCurrentDeltaPhase}
\end{figure}

For $q=2\cos(\pi/5)$ at $\delta=50$, the resolved DQC region spans a narrower range of $\Delta$ than the DDQC region in the same $(\tau,\gamma)$ window [Fig.~\ref{fig:DQCCurrentDeltaPhase}]. At unequal depths the initial DQC maps use periodic seeds at the deeper minimum, $q$ for $\Delta<0$ and $1$ for $\Delta>0$ (Sec.~\ref{ssec:pm}).

We follow the cut $(\tau,\gamma)=(-0.09,1.20)$ through the DQC region in Fig.~\ref{fig:DQCCurrentDeltaPhase}(c). At each $\Delta$ we compare DQC with BCC and HEX at the sampled scale, $q$ for $\Delta<0$ and $1$ for $\Delta\ge0$. BCC has lower free energy than HEX on both segments. The switch of reference at zero follows this sampling choice and does not locate a crossing of the two BCC branches.

\begin{figure}[!htbp]\centering\includegraphics[width=0.98\textwidth]{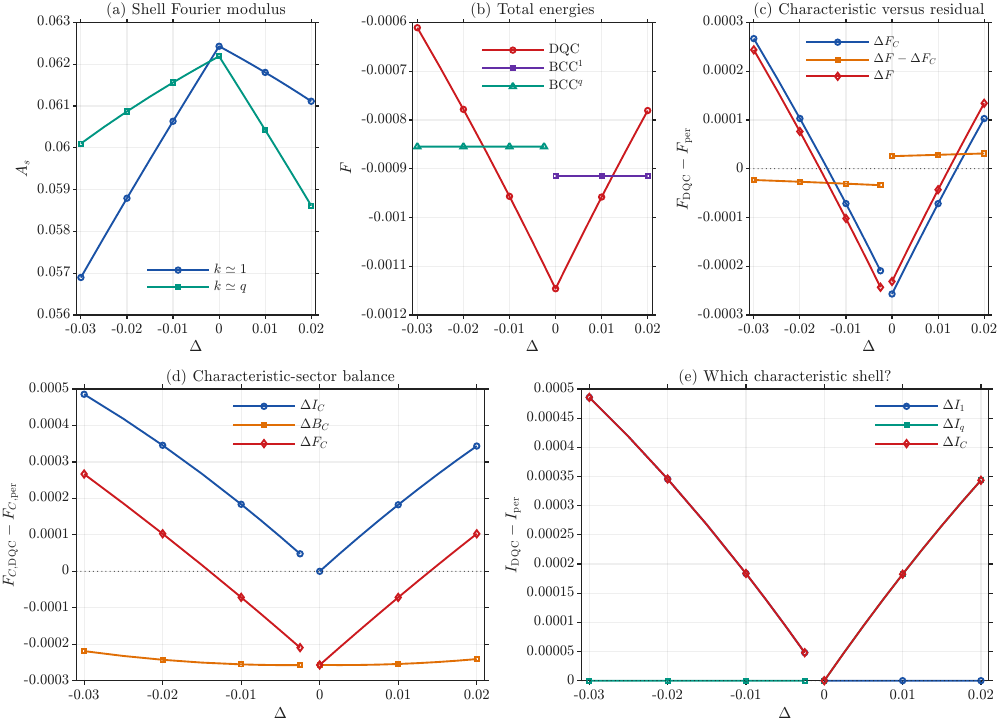}
\caption{DQC at $\delta=50$ and $(\tau,\gamma)=(-0.09,1.20)$. (a) Maximum Fourier amplitude $A_s$ within each preferred shell ($|k-s|\le0.05$, $s=1,q$). (b) Total free energies. (c) DQC-minus-BCC gap, preferred-shell contribution, and remainder $\Delta F_R+\Delta B_{CR}$ (orange). (d) Interaction and local contributions to $\Delta F_C$. (e) Shell contributions $\Delta I_1$ and $\Delta I_q$, obtained by summing $\hat G(k)|\hat\phi_{\mathbf k}|^2/2$ within each shell and subtracting the BCC sum from the DQC sum, as in main-text Fig.~3(e). Negative $\Delta F$ favors DQC over the sampled reference, BCC$^q$ for $\Delta<0$ and BCC$^1$ for $\Delta\ge0$.}\label{fig:DQCCurrentDeltaEnergy}\end{figure}

\begin{figure}[!htbp]
\centering\includegraphics[width=0.83\textwidth]{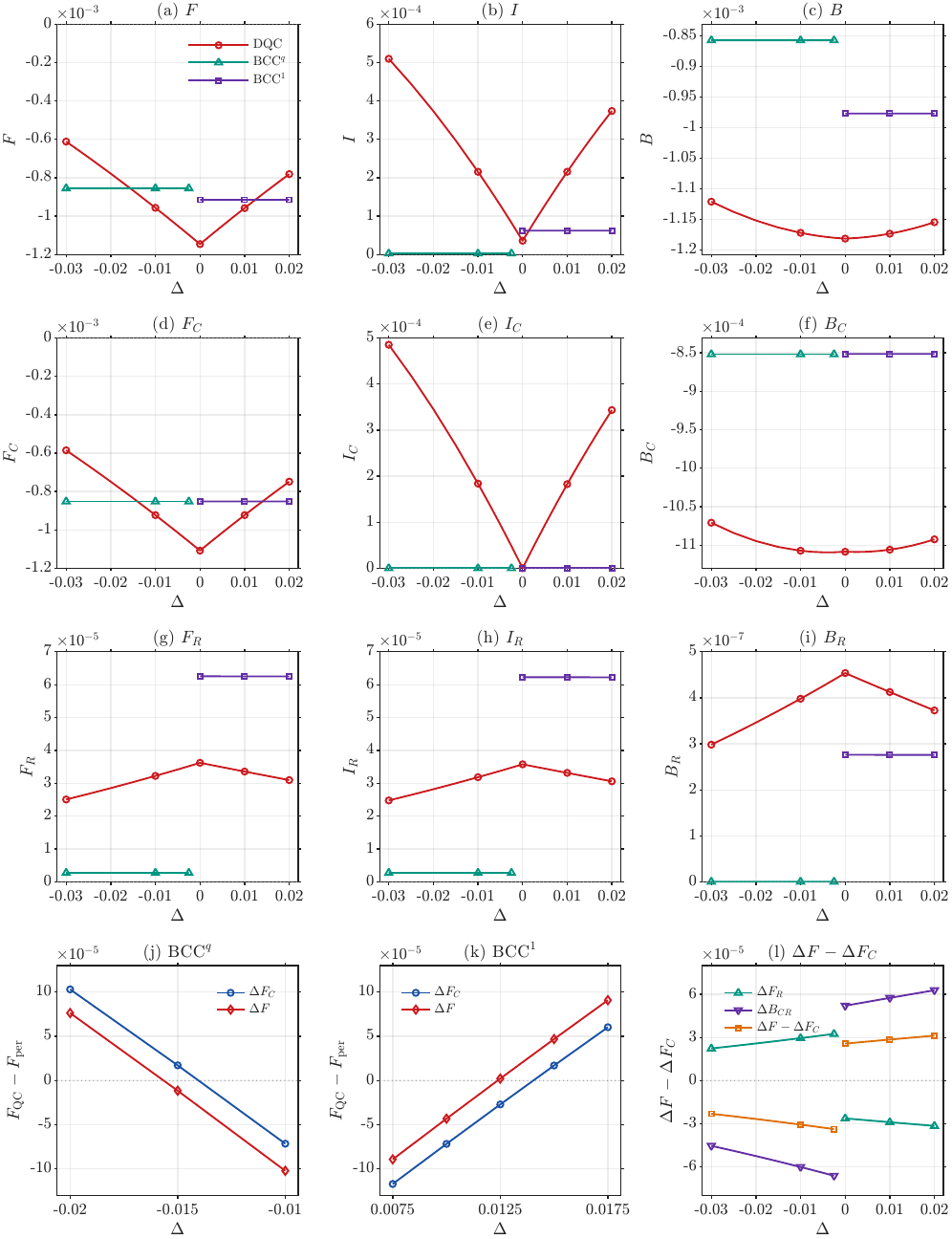}
\caption{DQC at $\delta=50$ and $(\tau,\gamma)=(-0.09,1.20)$. (a)--(i) Absolute energies $F$, $I$, and $B$ for $\phi$, $\phi_C$, and $\phi_R$ (rows). Each BCC branch remains ordered over its sampled range. (j),(k) DQC-minus-BCC gaps for the preferred shells at fixed coefficients and cell (blue circles) and for the full fields (red diamonds). (l) The orange curve in Fig.~\ref{fig:DQCCurrentDeltaEnergy}(c) and its two contributions. Only the full local energy includes $B_{CR}$. Curves break where the reference changes from BCC$^q$ to BCC$^1$ at $\Delta=0$.}\label{fig:dqc-depth-components}
\end{figure}

Both preferred shells remain occupied as DQC crosses BCC$^q$ for $-0.020<\Delta<-0.015$ and BCC$^1$ for $0.010<\Delta<0.0125$ [Fig.~\ref{fig:DQCCurrentDeltaEnergy}(a),(b)]. Within $C$, the local energy offsets part of the interaction penalty [panels (c)--(e)]. As for DDQC, $\Delta B_{CR}$ opposes and outweighs $\Delta F_R$. Relative to the zeros of $\Delta F_C$, the negative crossing moves away from zero and the positive crossing moves toward it [Fig.~\ref{fig:dqc-depth-components}(j)--(l)].

\FloatBarrier
\section{Barrier-height dependence at equal well depths}\label{ssec:bar}
With $\Delta=0$ we vary the barrier height and compare DDQC and DQC with their lowest-energy periodic competitors. Main-text Fig.~4 shows the DDQC phase diagrams. Both sets of phase diagrams cover $-0.1\le\tau\le0.05$ and $0\le\gamma\le1$ at $\delta=0.2$, $0.5$, $2$, $50$, and $100$. The DQC maps also include $\delta=5$.

\subsection{DDQC stability as the barrier height increases}\label{ssec:barrier-spectral-mechanism}
To determine how noncharacteristic modes affect phase competition, we compare DDQC with its lowest-energy periodic competitor along the cut $(\tau,\gamma)=(-0.01,0.4)$ in main-text Fig.~5. The periodic reference is HEX$^1$ at low barriers and BCC$^1$ from $\delta=0.4$ onward. The mode groups and removal contributions follow Sec.~\ref{ssec:mode-accounting}.

\subsubsection{\texorpdfstring{Fourier coefficients of DDQC and HEX$^1$}{Fourier coefficients of DDQC and HEX1}}
\begin{figure}[!htbp]\centering\includegraphics[width=\textwidth]{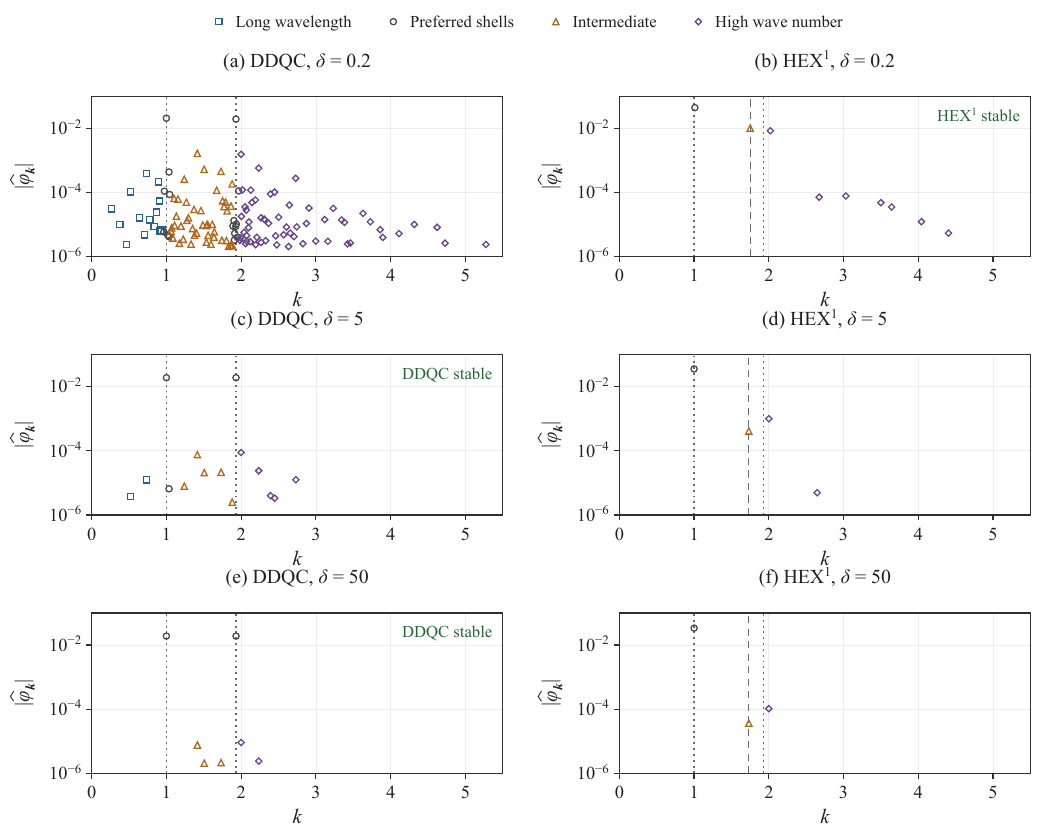}
\caption{Fourier coefficient magnitudes versus wave number for DDQC (left) and HEX$^1$ (right) at equal well depths and $(\tau,\gamma)=(-0.01,0.4)$. From top to bottom, $\delta=0.2,5,50$. Symbols distinguish long-wavelength modes $L$, the characteristic shells $C$, intermediate modes $M$, and high-wave-number modes $H$. All panels use the same vertical scale and show modes with $|\hat\phi_{\mathbf k}|>10^{-4}\max_{\mathbf k\ne0}|\hat\phi_{\mathbf k}|$. Dotted lines mark $k=1,q$. Dashed lines mark $\sqrt3\,k_1^*$ for HEX$^1$, with optimized fundamental wave number $k_1^*$. HEX$^1$ is stable at $\delta=0.2$. At $\delta=5$ and $50$, DDQC is stable and BCC$^1$ is the lowest-energy periodic phase. We track the same HEX$^1$ harmonics throughout. For the BCC$^1$ principal peak and outer-mode norm, see Fig.~\ref{fig:barrier-saturation-support}(a),(b).}\label{fig:barrier-radial-support}\end{figure}

Two fundamental wave vectors of length $k_1^*$ separated by an angle $\theta$ have a sum of length $2k_1^*\cos(\theta/2)$. Together with the negative of this sum they form a triad in the cubic term. In HEX$^1$, pairs separated by $60^\circ$ generate the strong peak at $\sqrt3\,k_1^*$ [Fig.~\ref{fig:barrier-radial-support}(b)]. DDQC also admits pairs separated by $90^\circ$, giving a peak at $\sqrt2\,k_1^*$ alongside that at $\sqrt3\,k_1^*$ [panel (a)]. Here $k_1^*$ is the optimized fundamental wave number near unity for each structure.

At $\delta=0.2$ both harmonics fall in $M$. The larger $\sqrt3$ peak of HEX$^1$ suggests that the cubic coupling to this band may favor the crystal. We test this by comparing the energy contributions of the entire band, including all mixed couplings involving $M$.

\subsubsection{Contributions of noncharacteristic modes to the free energy}\label{ssec:barrier-accounting}
We assess all modes outside the two characteristic-shell windows, $R=L\cup M\cup H$, including both the intermediate modes $M$ and the outer modes $L\cup H$. At fixed cell and retained coefficients, their combined contribution is
\[
F-F_C=F_{\rm mid}+F_{\rm out}=F_R+B_{CR}.
\]
The sequential decomposition in Sec.~\ref{ssec:mode-accounting} separates the intermediate and outer contributions while counting their mixed couplings once. Their DDQC-minus-periodic differences therefore sum to $\Delta F-\Delta F_C$.

\textit{Intermediate modes.} At $\delta=0.2$, the cubic contribution to the DDQC--HEX$^1$ gap in $M$ is $+114.56\times10^{-6}$ [main-text Fig.~5(d)]. The quartic term offsets about half this gain. Including both quadratic terms leaves $\Delta F_{\rm mid}=+36.78\times10^{-6}$, enough to overcome the DDQC advantage from the preferred shells and outer modes combined. At $\delta=0.3$ the full gap is negative, so the crossing lies between these two barriers [main-text Fig.~5(b)]. BCC$^1$ becomes the lowest-energy periodic reference at the next sampled barrier, $\delta=0.4$.

\begin{figure}[!htbp]
\centering\includegraphics[width=0.90\textwidth]{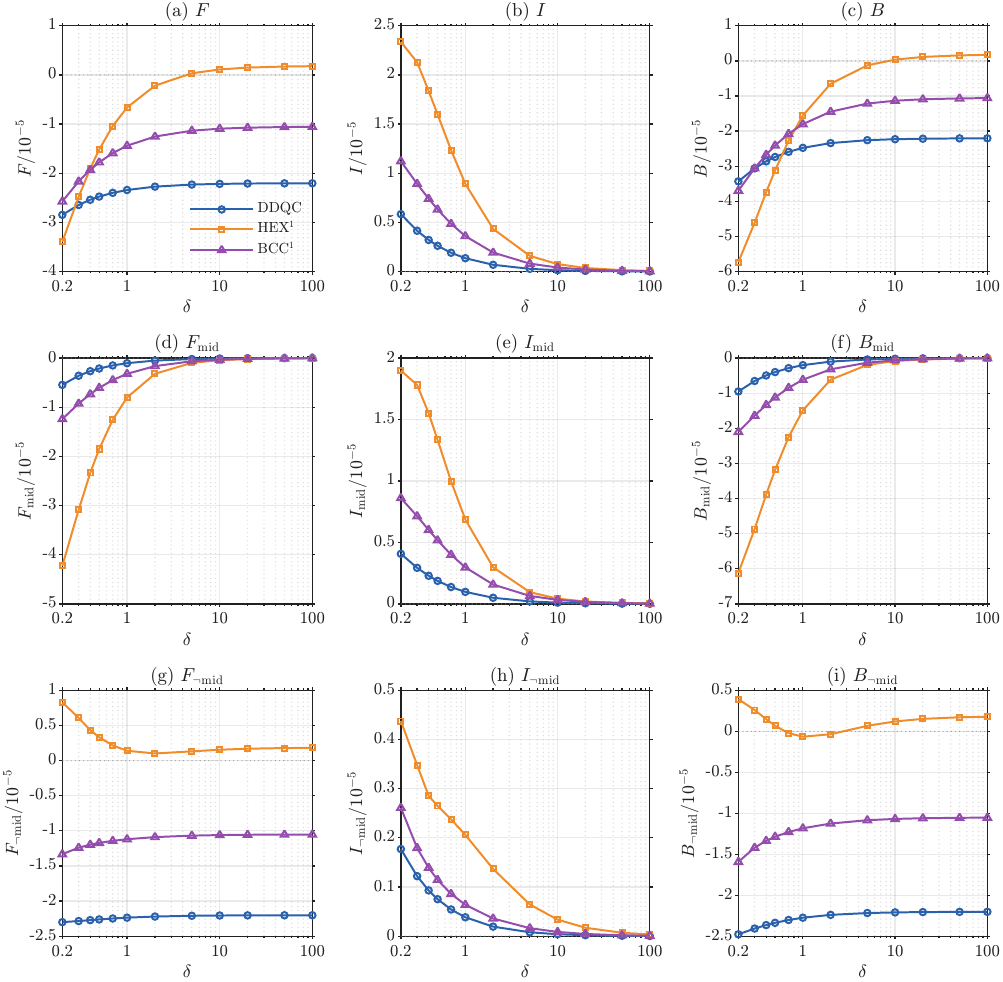}
\caption{Nine-panel energy accounting versus barrier height at equal well depths and $(\tau,\gamma)=(-0.01,0.4)$ for $\delta\ge0.2$. Columns show free energy $F$, interaction energy $I$, and local energy $B=B_2+B_3+B_4$; ordinates are in units of $10^{-5}$. The first row shows the complete-state energies. The second row shows intermediate-mode removal contributions. The third row shows the energies of the fields reconstructed from $C\cup L\cup H$ after removing the intermediate modes $M$.}\label{fig:barrier-nine-energy}
\end{figure}

Figure~\ref{fig:barrier-nine-energy} gives the absolute $F$, $I$, and $B$ of each state. In every column the complete energy equals the removal contribution plus the retained-field energy. The DDQC-minus-periodic difference in $F_{\rm mid}$ gives the intermediate-mode curve in main-text Fig.~5(c).

\begin{figure}[!htbp]\centering\includegraphics[width=\textwidth]{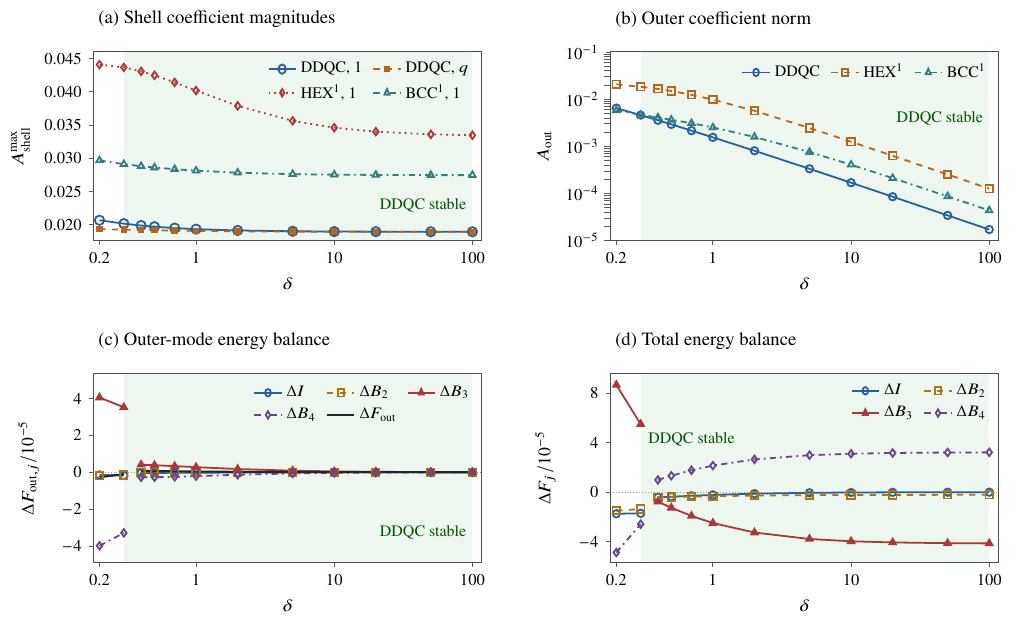}
\caption{Fourier coefficients and free-energy balance on the equal-depth DDQC cut at $(\tau,\gamma)=(-0.01,0.4)$. (a) Maximum Fourier coefficient magnitudes on both preferred shells for DDQC and on the unit shell for HEX$^1$ and BCC$^1$. (b) Outer-mode coefficient norm $A_{\rm out}$ for DDQC, HEX$^1$, and BCC$^1$. (c) Outer-mode contributions to the DDQC-minus-periodic free-energy difference. Their sum is $\Delta F_{\rm out}$ in main-text Fig.~5(c). (d) Complete-state DDQC-minus-periodic differences in $I$, $B_2$, $B_3$, and $B_4$. In (c) and (d), the breaks mark the change in the lowest-energy periodic phase from HEX$^1$ at $\delta=0.2,0.3$ to BCC$^1$ from $\delta=0.4$ onward. All panels cover $0.2\le\delta\le100$. Green shading marks the sampled range of DDQC stability.}\label{fig:barrier-saturation-support}\end{figure}

\textit{Outer modes.} The outer modes lie at $0<k<0.95$ or $k>q+0.05$. Their coefficient norm, $A_{\rm out}=(\sum_{\rm out}|\hat\phi_{\mathbf k}|^2)^{1/2}$, decreases with increasing barrier for DDQC, HEX$^1$, and BCC$^1$ [Fig.~\ref{fig:barrier-saturation-support}(b)]. For each energy term $j\in\{I,B_2,B_3,B_4\}$, the outer contribution is $F_{j,\rm out}=F_j[\phi_{\neg\mathrm{mid}}]-F_j[\phi_C]$, evaluated at fixed cell and retained coefficients. Couplings involving both outer and intermediate modes enter $F_{j,\rm mid}$. At $\delta=0.2$, the outer-mode cubic term favors HEX$^1$ and the quartic term favors DDQC by nearly the same amount, leaving a small net contribution favoring DDQC [panel (c)].

At high barriers the maximum Fourier coefficient magnitudes on the preferred shells level off [panel (a)], and both off-shell contributions to the DDQC-minus-BCC$^1$ gap tend to zero [main-text Fig.~5(b),(c)]. The complete-state cubic gain exceeds the quartic cost [Fig.~\ref{fig:barrier-saturation-support}(d)].

\FloatBarrier
\subsection{DQC stability as the barrier height increases}\label{ssec:dqc-barrier-energy}
\begin{figure}[!htbp]\centering\includegraphics[width=\textwidth]{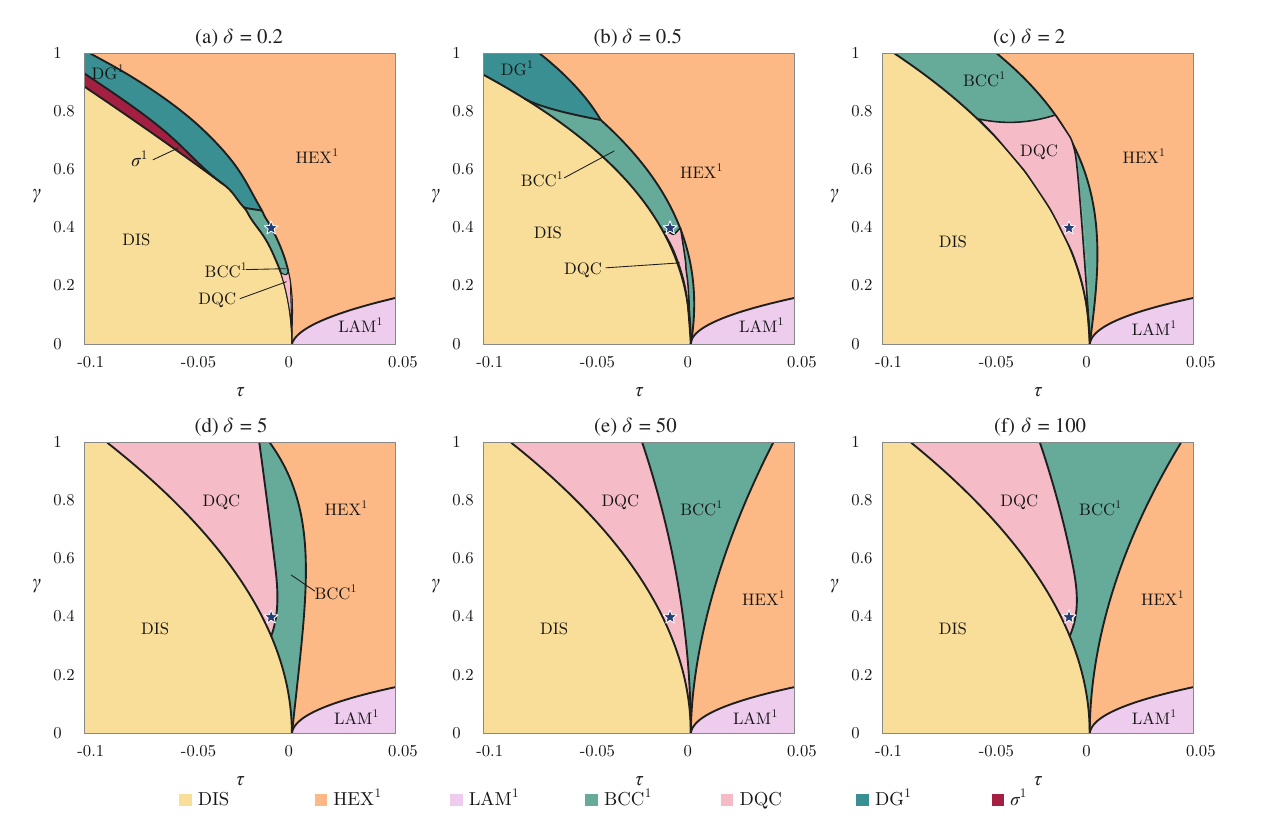}
\caption{DQC phase diagrams at equal well depths for $\delta=0.2,0.5,2,5,50,100$. In (a), DQC forms a narrow band between DIS and BCC$^1$ at low $\gamma$ and meets HEX$^1$ near its upper end. Blue stars mark the energy-analysis point $(\tau,\gamma)=(-0.01,0.4)$.}\label{fig:DQC-barrier-five-PD-SM}\end{figure}

At equal well depths, raising the barrier broadens the DQC stability region for $q=2\cos(\pi/5)$ [Fig.~\ref{fig:DQC-barrier-five-PD-SM}], as it does for DDQC [main-text Fig.~4]. To identify the modes responsible for this trend, we follow the same cut as for DDQC, $(\tau,\gamma)=(-0.01,0.4)$. BCC$^1$ is the lowest-energy periodic candidate along this cut. The free-energy gap $\Delta F=F_{\rm DQC}-F_{\rm BCC^1}$ changes from positive to negative between $\delta=0.5$ and $0.7$ [Fig.~\ref{fig:dqc-barrier-mechanism}(d)].

\subsubsection{Origin of the low-barrier periodic advantage}
Why does BCC$^1$ win at low barriers when the preferred shells favor DQC? Pairs of fundamental BCC wave vectors generate two secondary shells, as seen in reciprocal-lattice indices,
\[
\begin{aligned}
(1,1,0)+(1,-1,0)&=(2,0,0),\\
(1,1,0)+(1,0,1)&=(2,1,1).
\end{aligned}
\]
If $k_1^*$ denotes the $\{110\}$ radius, the $\{200\}$ and $\{211\}$ shells lie at $\sqrt2\,k_1^*$ and $\sqrt3\,k_1^*$ and contain 6 and 24 vectors, respectively, counting opposite vectors separately.

\begin{figure}[!htbp]
\centering\includegraphics[width=\textwidth,height=.85\textheight,keepaspectratio]{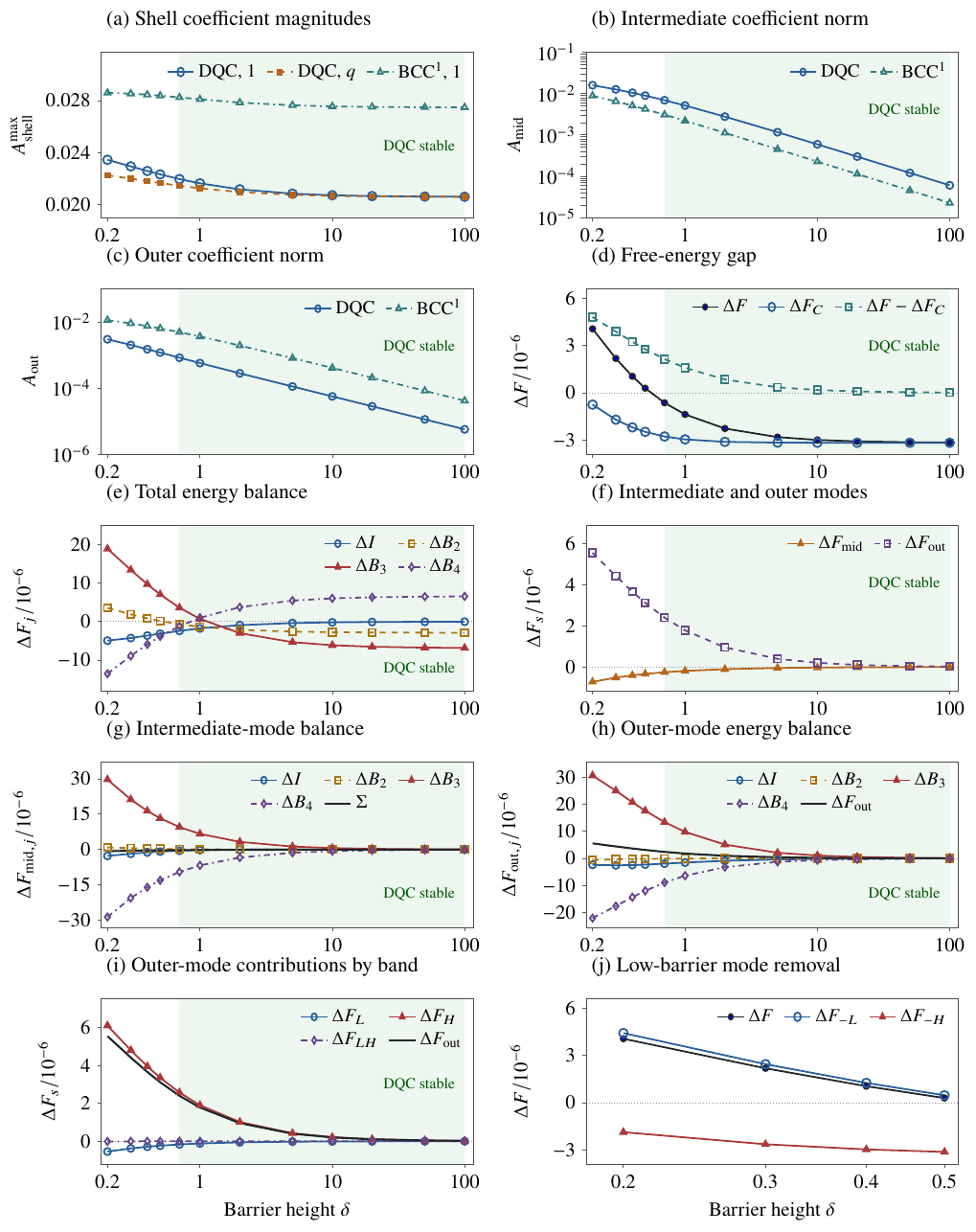}
\linespread{1}\selectfont
\caption{DQC and BCC$^1$ at $\Delta=0$, $(\tau,\gamma)=(-0.01,0.4)$. (a)--(c) Preferred-shell peaks and intermediate- and outer-mode norms. (d)--(h) DQC-minus-BCC$^1$ energy gaps and their decomposition. (i) Outer-mode contributions by wave-number band. (j) Gaps after removing $L$ or $H$ at fixed retained coefficients and cell. Green shading marks DQC stability.}\label{fig:dqc-barrier-mechanism}
\end{figure}

\begin{figure}[!htbp]\centering\includegraphics[width=\textwidth]{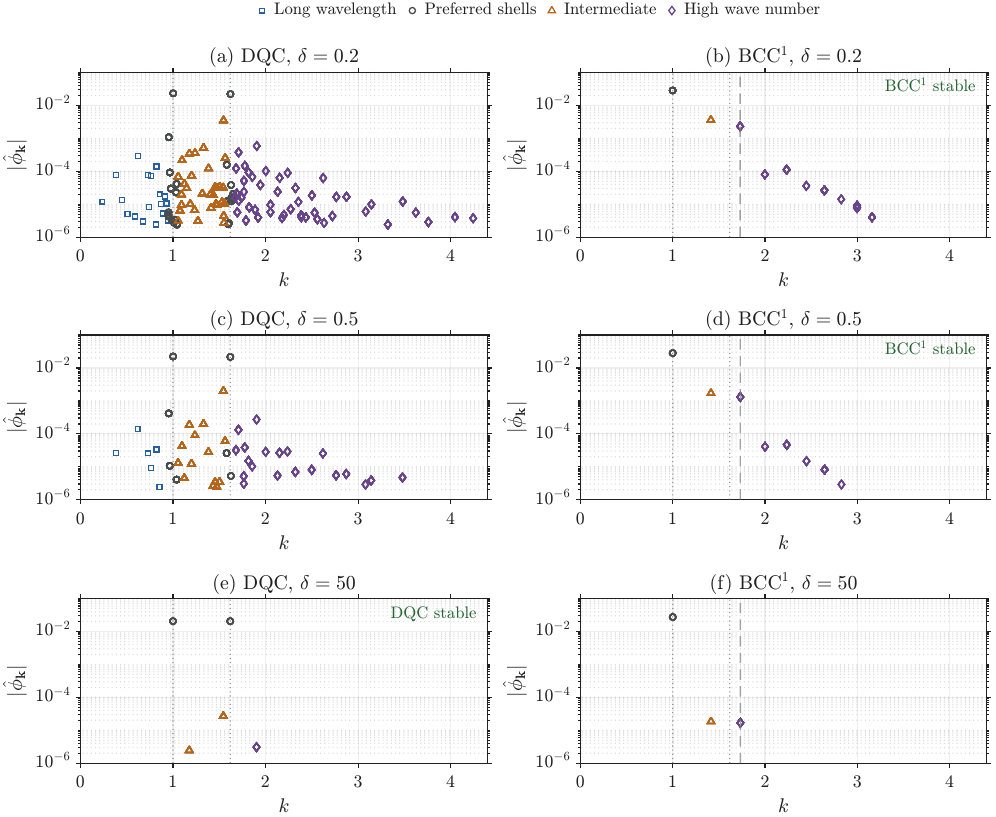}
\caption{Fourier coefficient magnitudes versus wave number for DQC (left) and BCC$^1$ (right) on the cut in Fig.~\ref{fig:dqc-barrier-mechanism} at $\delta=0.2,0.5,50$ (top to bottom). Symbols distinguish long-wavelength modes, the two preferred shells, intermediate modes, and high-wave-number modes. Only coefficients satisfying $|\hat\phi_{\mathbf k}|>10^{-4}\max_{\mathbf k\ne0}|\hat\phi_{\mathbf k}|$ are shown. Dotted lines mark $k=1,q$. In the BCC$^1$ panels the dashed line marks $\sqrt{3}\,k_1^*$, where $k_1^*$ is the optimized fundamental wave number.}\label{fig:dqc-barrier-spectra}\end{figure}

At $\delta=0.2$ the BCC peak at $k\simeq1.412$ in $M$ is larger than that at $k\simeq1.730$ in $H$ ($0.00364$ versus $0.00233$) [Fig.~\ref{fig:dqc-barrier-spectra}(b)]. In $M$ the quartic term nearly cancels the cubic gain ($-28.60$ and $+29.69$ in units of $10^{-6}$). Including the quadratic costs gives $\Delta F_{\rm mid}=-0.72\times10^{-6}$, slightly favoring DQC [Fig.~\ref{fig:dqc-barrier-mechanism}(g)].

Separating the outer modes using Eq.~\eqref{eq:outer-mode-accounting} shows that $H$ favors BCC$^1$ and $L$ favors DQC throughout the scan [Fig.~\ref{fig:dqc-barrier-mechanism}(i)]. The $L$--$H$ coupling contributes less than $0.25\%$ of $|\Delta F_{\rm out}|$. Couplings to $M$ enter $F_{\rm mid}$.

At $\delta=0.2$, the 24 vectors on the $\{211\}$ shell together carry $99.7\%$ of the BCC spectral weight $\sum_{\mathbf k\in H}|\hat\phi_{\mathbf k}|^2$ in $H$. In this band, the cubic gain ($+33.22\times10^{-6}$) outweighs the quartic contribution ($-23.78\times10^{-6}$) and the quadratic costs. The net contribution of the entire band, \mbox{$\Delta F_H=+6.09\times10^{-6}$}, favors BCC$^1$.

\begin{figure}[!htbp]\centering\includegraphics[width=0.90\textwidth]{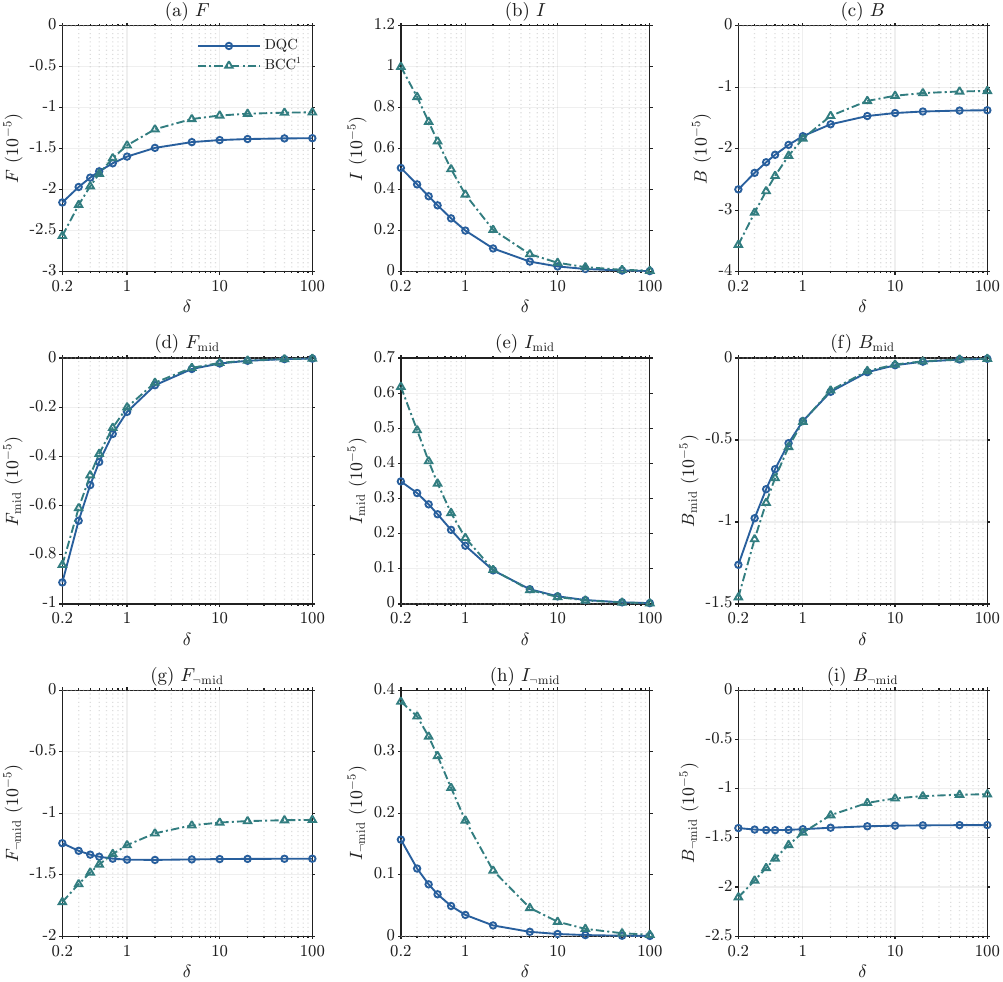}
\caption{Absolute energies of DQC and BCC$^1$ for the barrier scan in Fig.~\ref{fig:dqc-barrier-mechanism}. Columns give $F$, $I$, and $B=B_2+B_3+B_4$ in units of $10^{-5}$. Rows give the complete-state energies, the intermediate-mode contributions, and the energies after intermediate-mode removal with the cell and retained coefficients fixed.}\label{fig:dqc-barrier-nine-energy}\end{figure}

At each sampled $\delta$ from $0.2$ to $0.5$, only removal of $H$ reverses the DQC--BCC$^1$ ordering in the single-band tests [Figs.~\ref{fig:dqc-barrier-mechanism}(j) and~\ref{fig:dqc-barrier-nine-energy}(a),(g)]. At $\delta=0.2$, removing $M$ increases the BCC advantage despite the larger BCC peak in this band (Table~\ref{tab:band-comparison}).

\subsubsection{Effect of raising the barrier}
Two fundamental crystal wave vectors at $60^\circ$ generate the $\sqrt3\,k_1^*$ harmonic [Figs.~\ref{fig:barrier-radial-support}(b) and~\ref{fig:dqc-barrier-spectra}(b)]. Since $q_{\rm DQC}<\sqrt3<q_{\rm DDQC}$ and $k_1^*$ is close to unity, this harmonic lies in $M$ for HEX$^1$ and in $H$ for BCC$^1$. The peaks sample $\hat G(k)=c(k-q)^2$ on opposite sides of $q$. Raising the barrier increases both costs at fixed amplitude.

For DDQC, removing either $M$ or $H$ reverses the ordering at $\delta=0.2$, with a larger shift for $M$ (Table~\ref{tab:band-comparison}). Both deletions eliminate a large mixed contribution, $\Delta F_{MH}=+16.72\times10^{-6}$, assigned to $\Delta F_{\rm mid}$ in the sequential decomposition. This explains why deleting $H$ can reverse the ordering even though $\Delta F_{\rm out}$ favors DDQC after $M$ has been removed.

\begin{table}[!htbp]
\caption{QC-minus-crystal gaps in units of $10^{-6}$ at $\Delta=0$, $\delta=0.2$, $(\tau,\gamma)=(-0.01,0.4)$. For $\Delta F_{-X}$ we remove band $X$ from both full fields. All reconstructions retain the optimized cells and Fourier coefficients of the remaining modes. $X_*$ contains the crystal harmonic $\sqrt3\,k_1^*$.}\label{tab:band-comparison}
\centering\small
\setlength{\tabcolsep}{9pt}
\renewcommand{\arraystretch}{1.06}
\begin{tabular}{@{}lcc@{}}
\toprule
 & DDQC vs.\ HEX$^1$ & DQC vs.\ BCC$^1$\\
\midrule
Preferred ratio $q$ & $1.932$ & $1.618$\\
Harmonic $\sqrt3\,k_1^*$ & $1.750$ & $1.730$\\
Band $X_*$ & $M$ & $H$\\
\midrule
Preferred shells $\Delta F_C$ & $-28.57$ & $-0.75$\\
Complete fields $\Delta F$ & $+5.48$ & $+4.07$\\
Without $L$, $\Delta F_{-L}$ & $+5.70$ & $+4.43$\\
Without $M$, $\Delta F_{-M}$ & $-31.30$ & $+4.79$\\
Without $H$, $\Delta F_{-H}$ & $-8.62$ & $-1.87$\\
\midrule
Difference $\Delta F-\Delta F_{-X_*}$ & $+36.78$ & $+5.94$\\
\bottomrule
\end{tabular}
\end{table}

The three removal effects overlap [Eq.~\eqref{eq:dg-fk-mode-decomposition}]. The last row gives $\Delta F_{\rm mid}$ for DDQC. For DQC, $\Delta F-\Delta F_{-H}=\Delta F_H+\Delta F_{LH}+\Delta F_{MH}+\Delta F_{LMH}$ includes the couplings to $L$ and $M$. This gives \mbox{$+5.94\times10^{-6}$} compared with \mbox{$\Delta F_H=+6.09\times10^{-6}$} alone.

\begin{samepage}
On the DQC cut, the intermediate- and outer-mode norms decrease as the barrier rises [Fig.~\ref{fig:dqc-barrier-mechanism}(b),(c)]. The outer-mode gain for BCC$^1$ weakens, and the full gap approaches the preferred-shell gap favoring DQC [panels (d),(f)]. At high barriers the preferred-shell peak amplitudes level off [panel (a)]. At $\delta=100$, the cubic and quartic differences nearly cancel, leaving the quadratic local term $\Delta B_2$ to account for most of the DQC advantage [panel (e)].\par
\end{samepage}

\FloatBarrier
\subsection{High-barrier response of noncharacteristic modes}\label{ssec:high-barrier-asymptotics}
For both quasicrystals the full free-energy gap approaches $\Delta F_C$ as the barrier rises [main-text Fig.~5(b) and Fig.~\ref{fig:dqc-barrier-mechanism}(d)]. How fast do the additional modes decay, and how much do they lower each free energy? At fixed $q$ in our equal-depth model, the quadratic cost of each such mode grows linearly with $\delta$. For a finite nonzero limiting drive we expect both the induced amplitude and the energy gain to decay as $\delta^{-1}$.

For each branch we track the coefficient norm $A_R=(\sum_{\mathbf k\in R}|\hat\phi_{\mathbf k}|^2)^{1/2}$ and the energy lowering $F_C-F$. Here $R=L\cup M\cup H$, and $F_C=F[\phi_C]$ uses the cell and preferred-shell coefficients of the full field $\phi=\phi_C+\phi_R$.

\subsubsection{Origin of the noncharacteristic modes}
Start with $\phi_C$ alone. Products of two or three modes in $C$ contain sums of their wave vectors, and some of these sums lie in $R$. Thus the local cubic and quartic free-energy terms can favor a nonzero $\phi_R$ even when all its coefficients initially vanish. To see this, hold $\phi_C$ and the reciprocal cell fixed and expand in $\phi_R$. With $\langle\cdot\rangle$ denoting a spatial average, we obtain
\begin{equation}
\begin{aligned}
F[\phi_C+\phi_R]-F_C
={}&\big\langle(-\gamma\phi_C^2+\phi_C^3)\phi_R\big\rangle\\
&+\frac12\sum_{\mathbf k\in R}[\hat G(k)-\tau]\,|\hat\phi_{\mathbf k}|^2\\
&+\frac12\big\langle(-2\gamma\phi_C+3\phi_C^2)\phi_R^2\big\rangle
+O(\|\phi_R\|^3).
\end{aligned}
\label{eq:weak-mode-expansion}
\end{equation}
The first line gives the initial energy slope. For example, the term $-\gamma\phi_C^2$ drives modes at sums of two characteristic wave vectors. The lengths and directions of these sums depend on the shell geometry, so DDQC and DQC can drive different modes. The next two lines are quadratic in the induced field. The second line counts each Fourier mode separately, while the third couples different modes through $\phi_C$.

Only the coefficients in $R$ are free to adjust. Let $\mathcal P_R f$ be the field reconstructed from the Fourier coefficients of $f$ in $R$, so that $\mathcal P_R\phi=\phi_R$. For any allowed variation $v$ of $\phi_R$, Fourier orthogonality gives $\langle f v\rangle=\langle(\mathcal P_R f)v\rangle$. We can therefore take the derivatives of Eq.~\eqref{eq:weak-mode-expansion} directly within $R$. Denote the derivative of the linear term by $J$ and that of the quadratic terms by $H_R\phi_R$. They are
\begin{equation}
\begin{aligned}
J&=\mathcal P_R[-\gamma\phi_C^2+\phi_C^3],\\
H_R\phi_R&=(\mathcal G-\tau)\phi_R
+\mathcal P_R\big[(-2\gamma\phi_C+3\phi_C^2)\phi_R\big].
\end{aligned}
\label{eq:weak-mode-forcing}
\end{equation}
The products can generate wave vectors outside $R$, so $\mathcal P_R$ retains the part that acts on the allowed variations. The operator $\mathcal G$ multiplies each Fourier coefficient by $\hat G(k)$ and therefore already maps $\phi_R$ into $R$.

\subsubsection{Induced field and energy lowering}
The initial slope $J$ tells us whether adding modes in $R$ can lower the energy. To find how far the coefficients adjust, retain the terms through second order in Eq.~\eqref{eq:weak-mode-expansion}. Their sum is
\[
Q[\phi_R]=\langle J,\phi_R\rangle+\tfrac12\langle\phi_R,H_R\phi_R\rangle,
\]
where $\langle u,v\rangle=\langle uv\rangle$ for real fields. Changing $\phi_R$ by $t v$ gives the slope
\[
\begin{aligned}
\left.\frac{d}{dt}Q[\phi_R+t v]\right|_{t=0}
&=\langle J,v\rangle+\tfrac12\langle v,H_R\phi_R\rangle
  +\tfrac12\langle\phi_R,H_R v\rangle\\
&=\langle v,J+H_R\phi_R\rangle .
\end{aligned}
\]
The two half terms are equal by symmetry of $H_R$. At a minimum the slope vanishes for every allowed $v$. Since $J+H_R\phi_R$ lies in $R$, this requires $H_R\phi_R=-J$. For positive definite $H_R$, the solution $\phi_R=-H_R^{-1}J$ is the unique minimizer of $Q$.

The same balance gives the energy at the minimum. Replacing $H_R\phi_R$ by $-J$ in the quadratic term gives
\[
Q_{\min}=\langle J,\phi_R\rangle-\tfrac12\langle\phi_R,J\rangle
=\tfrac12\langle J,\phi_R\rangle .
\]
Thus the quadratic cost offsets half the energy gain from the linear term. Substituting the minimizing field and neglecting terms of third and higher order for weak induced modes yields
\begin{equation}
\phi_R\simeq-H_R^{-1}J,\qquad
F[\phi_C+\phi_R]-F_C\simeq-\tfrac12\langle J,H_R^{-1}J\rangle .
\label{eq:weak-mode-relaxation}
\end{equation}

\subsubsection{Dependence on barrier height}
For the equal-depth three-parabola kernel used here, $G_1=G_q=0$ and $G_p=\delta$. At fixed $q$, the coefficients of the three parabolas satisfy $a=b=c=8\delta/(q-1)^2$ and the joins stay at the same wave numbers. Raising $\delta$ therefore rescales the whole kernel, $\hat G(k;\delta)=\delta g_q(k)$ with $g_q(k)=\hat G(k;1)$. Thus $D_k=\delta g_q(k)-\tau$ grows linearly with $\delta$ at each fixed wave number in $R$.

We can now express the balance $H_R\phi_R=-J$ at a single wave vector $\mathbf k\in R$. Put $m=-2\gamma\phi_C+3\phi_C^2$ and let $J_{\mathbf k}$ denote the Fourier coefficient of $J$. Equation~\eqref{eq:weak-mode-forcing} gives
\[
D_k\hat\phi_{\mathbf k}+\widehat{m\phi_R}(\mathbf k)=-J_{\mathbf k},
\qquad
\hat\phi_{\mathbf k}
=-\frac{J_{\mathbf k}}{D_k}-\frac{\widehat{m\phi_R}(\mathbf k)}{D_k}.
\]
The first contribution on the right is the direct response to the characteristic modes. The second comes from coupling to modes already present in $\phi_R$. Its numerator therefore decreases as those modes weaken.

To estimate its size, take the norm $\|u\|=\langle u^2\rangle^{1/2}$ over the retained field. Write $d_{\min}=\min_{\mathbf k\in R}D_k$. This minimum grows in proportion to $\delta$ because $g_q(k)$ is bounded away from zero on $R$. The largest magnitude of the local multiplier, $\|m\|_\infty$, stays bounded if $\phi_C$ stays bounded. The diagonal operator multiplies every coefficient in $R$ by at least $d_{\min}$, whereas the norm of $\mathcal P_R(m\phi_R)$ is at most $\|m\|_\infty\|\phi_R\|$. The balance above then gives
\[
d_{\min}\|\phi_R\|
\leq\|(\mathcal G-\tau)\phi_R\|
\leq\|J\|+\|m\|_\infty\|\phi_R\|.
\]
For $d_{\min}>\|m\|_\infty$ this implies $\|\phi_R\|\leq\|J\|/(d_{\min}-\|m\|_\infty)=O(\delta^{-1})$ for bounded $J$. The coupling term $\widehat{m\phi_R}(\mathbf k)$ is consequently $O(\delta^{-1})$. Dividing by $D_k$ makes its contribution to the Fourier coefficient $O(\delta^{-2})$. A mode for which $J_{\mathbf k}=0$ can still be excited by this smaller term.

At high barriers, $D_k\sim\delta g_q(k)$ for each retained mode in $R$. If the characteristic field and cell approach finite limits, a mode with nonzero limiting drive has amplitude $|\hat\phi_{\mathbf k}|\sim |J_{\mathbf k}|/[\delta g_q(k)]$. At the quadratic minimum, $F_C-F\simeq\tfrac12\langle\phi_R,H_R\phi_R\rangle$. The leading stiffness is proportional to $\delta$, so substituting the induced amplitudes gives
\begin{equation}
\begin{aligned}
A_R=\|\phi_R\| &\propto \delta^{-1},\\
F_C-F &\sim \frac12\sum_{\mathbf k\in R}
\delta g_q(k)\left|\frac{J_{\mathbf k}}{\delta g_q(k)}\right|^2
\propto \delta\,(\delta^{-1})^2=\delta^{-1}.
\end{aligned}
\label{eq:high-barrier-mode-response}
\end{equation}

\subsubsection{Numerical test for DDQC and DQC}\label{ssec:high-barrier-test}
\begin{figure}[!htbp]
\centering\includegraphics[width=\textwidth]{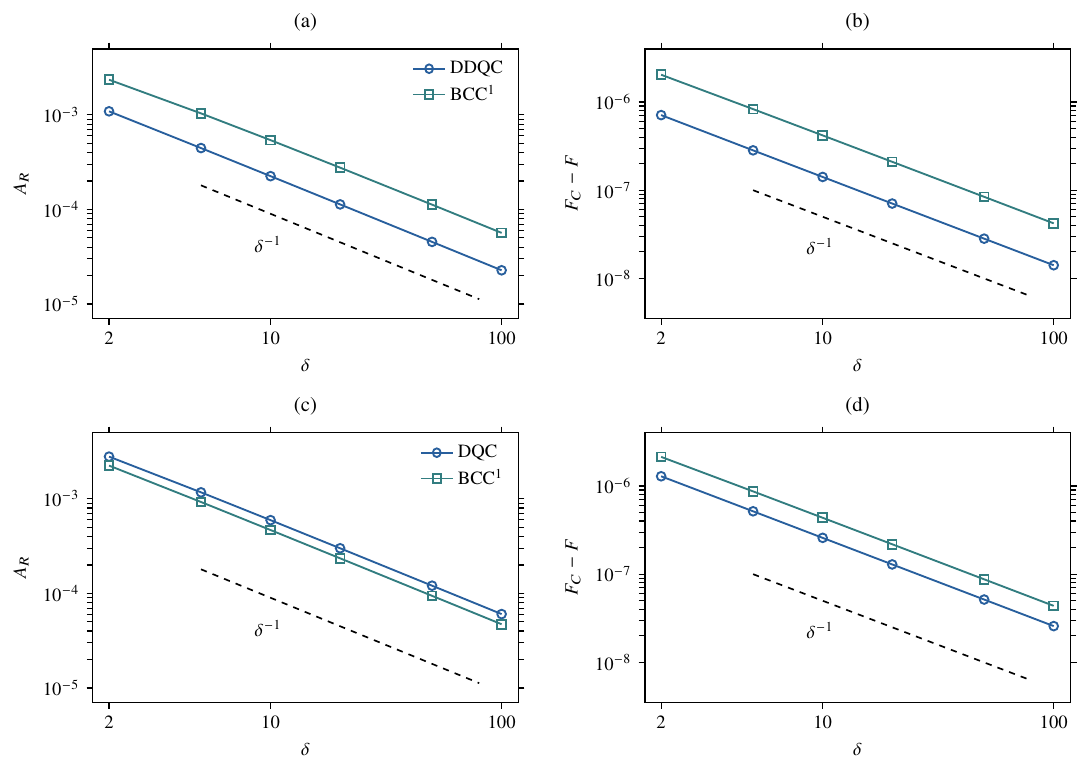}
\caption{High-barrier behavior at equal well depths and $(\tau,\gamma)=(-0.01,0.4)$. (a),(b) DDQC and BCC$^1$ for $q=2\cos(\pi/12)$; (c),(d) DQC and BCC$^1$ for $q=2\cos(\pi/5)$. Left: coefficient norm $A_R$ for the noncharacteristic modes. Right: energy lowering $F_C-F$ relative to the field reconstructed from the characteristic modes, with the coefficients and cell fixed. Dashed reference lines indicate $\delta^{-1}$ with arbitrary normalization. Symbols show results at $\delta=2,5,10,20,50,100$. The logarithmic fits use $\delta=20,50,100$.}\label{fig:high-barrier-asymptotics}
\end{figure}

We test the predicted $\delta^{-1}$ decay of $A_R$ and $F_C-F$ on each branch separately. Figure~\ref{fig:high-barrier-asymptotics} compares DDQC, DQC, and their respective BCC$^1$ references at $(\tau,\gamma)=(-0.01,0.4)$. Panels (a) and (c) show the norm $A_R$ of all noncharacteristic modes. Panels (b) and (d) show how much those modes lower the energy of the same structure, $F_C-F$. At each point we obtain $F_C$ by removing $R$ from the converged field with the cell and retained coefficients fixed, so the lowering includes the coupling between $C$ and $R$.

Fits at $\delta=20,50,100$ give $A_R\propto\delta^{-0.997}$ for DDQC and $A_R\propto\delta^{-0.996}$ for DQC. The fitted exponent for $F_C-F$ is $-1.000$ in both cases. The BCC$^1$ branches show the same trend. Individual Fourier coefficients also show the predicted halving. For the DDQC peaks at $k=\sqrt2,\sqrt3$ and the DQC peaks at $k\simeq0.618034,1.902113$, the magnitudes at $\delta=100$ are between $0.4999$ and $0.5005$ times their values at $\delta=50$. Thus the two preferred shells capture the competition increasingly well at high barriers. At low barriers, the additional modes can reverse the ordering (Table~\ref{tab:band-comparison}).

\FloatBarrier
\section{Fourier-truncation convergence}\label{ssec:fourier-convergence}
For each QC, we test Fourier convergence on either side of its free-energy crossing with a periodic competitor along the well-depth and barrier-height cuts. At each resolution we initialize the field with Fourier coefficients mapped from a converged solution and reoptimize the real, zero-mean field together with the QC scale $s$ or the allowed periodic-cell variables. For these checks, the field-gradient tolerance is tightened to $10^{-10}$, the successive energy-change tolerance to $10^{-16}$, and the cell-gradient tolerance to $10^{-9}$.

\subsection{Well-depth imbalance at fixed barrier height}
Table~\ref{tab:unequal-depth-grid-convergence} tests the positive-$\Delta$ crossings with BCC$^1$ at $\delta=50$. Refinement changes each gap by less than $10^{-15}$ and preserves its sign. The DDQC cut brackets the crossing between $0.060$ and $0.065$, and the DQC cut between $0.0100$ and $0.0125$. These intervals locate crossings along fixed cuts. The limits discussed in Sec.~\ref{ssec:ddqc-unequal-checks} refer to the disappearance of the DDQC region across the sampled $(\tau,\gamma)$ plane.

\begin{table}[!htbp]
\caption{Fourier-resolution check at unequal well depths and $\delta=50$ along the DDQC cut $(\tau,\gamma)=(-0.1,2)$ and the DQC cut $(-0.09,1.2)$. The QC and BCC$^1$ grids contain $N_{\rm Q}^4$ and $N_{\rm B}^3$ Fourier coefficients, respectively. A negative $\Delta F=F_{\rm QC}-F_{\rm BCC^1}$ favors the QC.}\label{tab:unequal-depth-grid-convergence}
\centering\small
\setlength{\tabcolsep}{4pt}
\begin{tabular}{lccrrr}
\toprule
QC & $\Delta$ & $(N_{\rm Q},N_{\rm B})$ & $10^5F_{\rm QC}$ & $10^5F_{\rm BCC^1}$ & $10^6\Delta F$\\
\midrule
DDQC & $0.060$ & $(24,64)$ & $-2904.88107750$ & $-2903.49783043$ & $-13.83247073$\\
 & $0.060$ & $(32,96)$ & $-2904.88107750$ & $-2903.49783043$ & $-13.83247073$\\
\addlinespace
 & $0.065$ & $(24,64)$ & $-2875.29962256$ & $-2903.49429971$ & $+281.94677159$\\
 & $0.065$ & $(32,96)$ & $-2875.29962256$ & $-2903.49429971$ & $+281.94677159$\\
\midrule
DQC & $0.0100$ & $(16,48)$ & $-95.79976456$ & $-91.48882170$ & $-43.10942865$\\
 & $0.0100$ & $(24,64)$ & $-95.79976456$ & $-91.48882170$ & $-43.10942865$\\
\addlinespace
 & $0.0125$ & $(16,48)$ & $-91.26846552$ & $-91.48845194$ & $+2.19986415$\\
 & $0.0125$ & $(24,64)$ & $-91.26846552$ & $-91.48845194$ & $+2.19986415$\\
\bottomrule
\end{tabular}
\end{table}

\subsection{Barrier height at equal well depths}
The barrier-height tests use $\Delta=0$ and $(\tau,\gamma)=(-0.01,0.4)$ for both QCs.

\textit{DDQC--HEX energy gap.} Table~\ref{tab:ddqc-grid-convergence} gives the DDQC and HEX$^1$ free energies at the low-barrier point $\delta=0.2$ and at $\delta=0.3$, on the other side of their crossing along the cut in main-text Fig.~5. DDQC uses $N_{\rm Q}^4$ coefficients with $N_{\rm Q}=16,24,32$, and HEX$^1$ uses $N_{\rm H}^2$ with $N_{\rm H}=48,64,96$. Main-text Fig.~5 uses the $(24^4,64^2)$ states at these barriers. Refining to $(32^4,96^2)$ changes $F_{\rm DDQC}-F_{\rm HEX^1}$ by $1.97\times10^{-13}$ at $\delta=0.2$ and less than $1.2\times10^{-16}$ at $\delta=0.3$. These changes are much smaller than the corresponding energy gaps, $+5.47770\times10^{-6}$ and $-1.65002\times10^{-6}$. Even the coarsest pair differs from the finest by less than $2.7\times10^{-11}$ in the complete-state gap. The energy gaps evaluated after removing $M$ or retaining only $C$, with the coefficients and cells fixed, change by less than $4.0\times10^{-12}$ between the standard and finest resolutions; their signs also remain unchanged.

\begin{table}[!htbp]
\caption{Fourier-resolution check for DDQC and HEX$^1$. $N_{\rm Q}$ and $N_{\rm H}$ count the retained Fourier indices per reciprocal-space direction in the four-dimensional periodic representation of DDQC and the two-dimensional HEX$^1$ calculation, respectively; the total numbers of coefficients are $N_{\rm Q}^4$ and $N_{\rm H}^2$. Each row contains independently reoptimized complete-state energies. The columns headed $10^5F$ and $10^6\Delta F$ report the corresponding scaled energies, with $\Delta F=F_{\rm DDQC}-F_{\rm HEX^1}$. Extra digits are retained to show changes with resolution.}\label{tab:ddqc-grid-convergence}
\centering\small
\setlength{\tabcolsep}{4pt}
\begin{tabular}{ccrrr}
\toprule
$\delta$ & $(N_{\rm Q},N_{\rm H})$ & $10^5F_{\rm DDQC}$ & $10^5F_{\rm HEX^1}$ & $10^6\Delta F$\\
\midrule
$0.2$ & $(16,48)$ & $-2.84583765562$ & $-3.39360998734$ & $+5.4777233172$\\
$0.2$ & $(24,64)$ & $-2.84584033349$ & $-3.39360998734$ & $+5.4776965385$\\
$0.2$ & $(32,96)$ & $-2.84584035319$ & $-3.39360998734$ & $+5.4776963415$\\
\addlinespace
$0.3$ & $(16,48)$ & $-2.64468036068$ & $-2.47967834752$ & $-1.6500201317$\\
$0.3$ & $(24,64)$ & $-2.64468038783$ & $-2.47967834752$ & $-1.6500204031$\\
$0.3$ & $(32,96)$ & $-2.64468038784$ & $-2.47967834752$ & $-1.6500204032$\\
\bottomrule
\end{tabular}
\end{table}

\textit{DQC--BCC energy gap.} At each Fourier resolution, BCC$^1$ has the lower free energy at $\delta=0.5$ and DQC at $\delta=0.7$ (Table~\ref{tab:dqc-bcc-grid-convergence}).

\begin{table}[!htbp]
\caption{Fourier-resolution check for DQC and BCC$^1$. The grids contain $N_{\rm Q}^4$ and $N_{\rm B}^3$ coefficients, respectively; $\Delta F=F_{\rm DQC}-F_{\rm BCC^1}$.}\label{tab:dqc-bcc-grid-convergence}
\centering\small
\setlength{\tabcolsep}{4pt}
\begin{tabular}{ccrrr}
\toprule
$\delta$ & $(N_{\rm Q},N_{\rm B})$ & $10^5F_{\rm DQC}$ & $10^5F_{\rm BCC^1}$ & $10^6\Delta F$\\
\midrule
$0.5$ & $(16,48)$ & $-1.77620169023$ & $-1.80560531400$ & $+0.2940362377$\\
$0.5$ & $(24,64)$ & $-1.77620173666$ & $-1.80560531400$ & $+0.2940357733$\\
$0.5$ & $(32,96)$ & $-1.77620173669$ & $-1.80560531400$ & $+0.2940357730$\\
\addlinespace
$0.7$ & $(16,48)$ & $-1.67822293519$ & $-1.61475486387$ & $-0.6346807133$\\
$0.7$ & $(24,64)$ & $-1.67822293811$ & $-1.61475486387$ & $-0.6346807425$\\
$0.7$ & $(32,96)$ & $-1.67822293811$ & $-1.61475486387$ & $-0.6346807425$\\
\bottomrule
\end{tabular}
\end{table}

On the equal-depth cut, the periodic phase has lower free energy at the lower barrier and the QC at the higher barrier at every resolution tested. The DDQC--HEX$^1$ crossing therefore lies in $0.2<\delta<0.3$, and the DQC--BCC$^1$ crossing in $0.5<\delta<0.7$.

\FloatBarrier
\section{Periodic competitors at equal well depths}\label{ssec:periodic-competitors}
A periodic crystal can favor one of the two preferred wave numbers even when the interaction minima are equally deep. We use BCC to illustrate how the full interaction profile selects between the two scales. We then examine how modes outside the preferred shells distinguish periodic structures that share the same fundamental scale.

\subsection{Scale selection at equal well depths: the BCC example}\label{ssec:equal-depth-periodic}
Why does BCC select one scale when the wells are equally deep? Consider $q=2\cos(\pi/5)$ and $(\tau,\gamma)=(-0.01,0.4)$ in Fig.~\ref{fig:DQC-barrier-five-PD-SM}. For $s=1$ or $q$, assigning the same real coefficient $a_s$ to the 12 fundamental BCC wave vectors gives
\begin{equation}
\begin{aligned}
I_{\rm fund}^{\mathrm{BCC}^s}&=6\hat G(s)a_s^2,\\
B_{\rm fund}^{\mathrm{BCC}^s}&=-6\tau a_s^2-16\gamma a_s^3+135a_s^4.
\end{aligned}
\label{eq:bcc-fundamental-energy}
\end{equation}
Rescaling the fundamental shell preserves every wave-vector sum that vanishes, so the coefficients in $B_{\rm fund}$ are unchanged. Since $\hat G(1)=\hat G(q)=0$, independent minimization gives the same single-shell energy $F_{\rm fund}$ at both scales.

In a fully optimized field $\phi^{(s)}$, the harmonics can also change the fundamental amplitude and wave number. Retain the fundamental shell $\phi_{\rm f}^{(s)}$ at its optimized coefficients and cell, and define $D_j^{(s)}=F_j[\phi^{(s)}]-F_j[\phi_{\rm f}^{(s)}]$. The BCC$^1$-minus-BCC$^q$ gap is
\begin{equation}
F[\phi^{(1)}]-F[\phi^{(q)}]
=\bigl(F[\phi_{\rm f}^{(1)}]-F[\phi_{\rm f}^{(q)}]\bigr)
 +\bigl(D_F^{(1)}-D_F^{(q)}\bigr).
\end{equation}
At $\delta=2$, the retained fundamentals alone slightly favor BCC$^q$ ($+0.0215\times10^{-6}$). The harmonics and their couplings contribute $-2.0414\times10^{-6}$, reversing the ordering to favor BCC$^1$ by $2.0199\times10^{-6}$.

\begin{figure}[!htbp]
\centering\includegraphics[width=\textwidth]{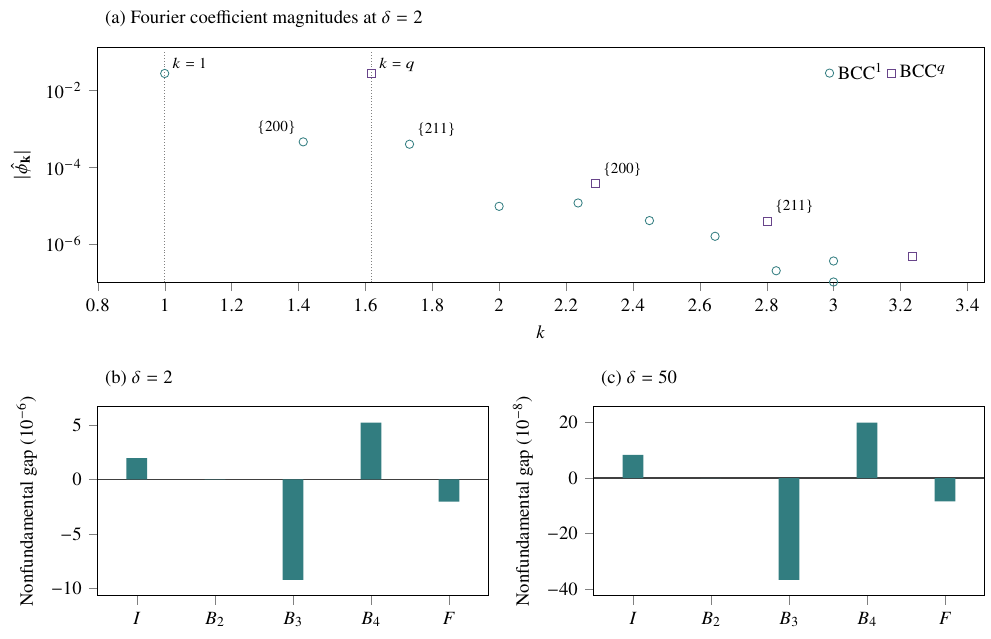}
\caption{Fourier modes of BCC$^1$ and BCC$^q$ and their contributions to the free energy at equal well depths, $q=2\cos(\pi/5)$ and $(\tau,\gamma)=(-0.01,0.4)$. (a) Fourier coefficient magnitudes $|\hat\phi_{\mathbf k}|$ versus $k=|\mathbf k|$ at $\delta=2$ for modes with $|\hat\phi_{\mathbf k}|>10^{-7}$ in the displayed range. Dotted lines mark the two minima. (b),(c) BCC$^1$-minus-BCC$^q$ differences in the nonfundamental energy contributions at $\delta=2$ and $50$, in units of $10^{-6}$ and $10^{-8}$, respectively. For each branch the nonfundamental contribution is $F_j[\phi]-F_j[\phi_{\rm f}]$. Negative gap contributions favor BCC$^1$.}\label{fig:equal-depth-periodic}
\end{figure}

Figure~\ref{fig:equal-depth-periodic}(a) plots the magnitude $|\hat\phi_{\mathbf k}|$ of each resolved Fourier mode against $k=|\mathbf k|$ for the two BCC branches at $\delta=2$. In BCC$^1$, the $\{200\}$ and $\{211\}$ shells lie at $k\simeq1.414$ and $1.732$, on either side of the second minimum at $q\simeq1.618$. In BCC$^q$, the same shells lie farther up the outer branch at $k\simeq2.288$ and $2.803$. For a mode on the $\{211\}$ shell, $|\hat\phi_{\mathbf k}|$ is about $4.0\times10^{-4}$ for BCC$^1$ and $3.9\times10^{-6}$ for BCC$^q$.

Panels (b) and (c) of Fig.~\ref{fig:equal-depth-periodic} resolve $D_j^{(1)}-D_j^{(q)}$ at $\delta=2$ and $50$. For either branch, write $\phi=\phi_{\rm f}+\phi_{\rm h}$ with $\phi_{\rm h}$ containing all higher harmonics. The cubic contribution is
\begin{equation}
B_3[\phi]-B_3[\phi_{\rm f}]=-\frac{\gamma}{3}\left\langle
3\phi_{\rm f}^2\phi_{\rm h}+3\phi_{\rm f}\phi_{\rm h}^2+\phi_{\rm h}^3
\right\rangle,
\end{equation}
which counts all triads involving a higher harmonic. Rescaling the BCC lattice preserves the triad condition $\mathbf k_1+\mathbf k_2+\mathbf k_3=0$ but changes the cost of each harmonic. With comparable fundamental amplitudes, the larger $\{200\}$ and $\{211\}$ amplitudes in BCC$^1$ strengthen its cubic couplings. The term $-\gamma\langle\phi_{\rm f}^2\phi_{\rm h}\rangle$ accounts for $98.1\%$ and $99.9\%$ of the difference in nonfundamental cubic energy at $\delta=2$ and $50$, respectively. This cubic gain outweighs the interaction and quartic costs at both barriers. The shape of $\hat G(k)$ away from its minima thus lifts the single-shell degeneracy.

\newpage
\subsection{Fourier modes of DG and Frank--Kasper phases}\label{ssec:dg-fk-modes}
\begin{figure}[!htbp]
\centering\includegraphics[width=0.92\textwidth]{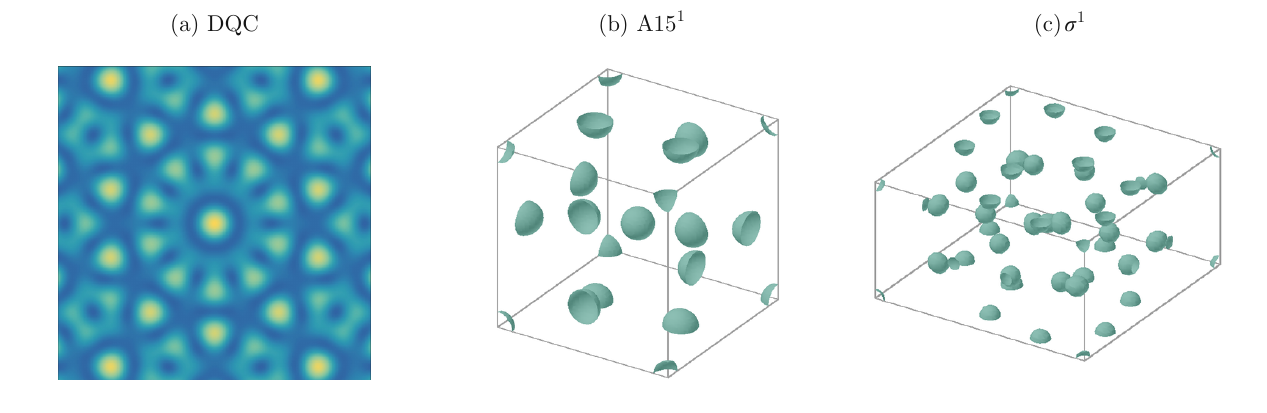}
\caption{Representative structures for the DQC kernel at equal well depths. (a) DQC density section on $[-18,18]^2$ at $\delta=50$ and $(\tau,\gamma)=(-0.10,2)$. (b) A15$^1$ and (c) $\sigma^1$ density isosurfaces in their conventional cells at $(\tau,\gamma)=(-0.10,0.90)$ and $\delta=0.2$, using the same converged fields as in Fig.~\ref{fig:dg-fk-spectra}(b),(c). Superscript $1$ denotes the dominant Fourier shell near $k=1$.}\label{fig:dqc-structure-support}
\end{figure}

At low barrier height, the double gyroid (DG$^1$) and the Frank--Kasper phases A15$^1$ and $\sigma^1$ all admit converged states with fundamental modes near $k=1$. Their common scale makes them a useful comparison: which other wave numbers contribute to the free-energy differences among these structures? Figure~\ref{fig:dqc-structure-support} illustrates DQC and representative A15$^1$ and $\sigma^1$ fields at the parameters stated in its caption.

\begin{figure}[!htbp]
\centering\includegraphics[width=\textwidth]{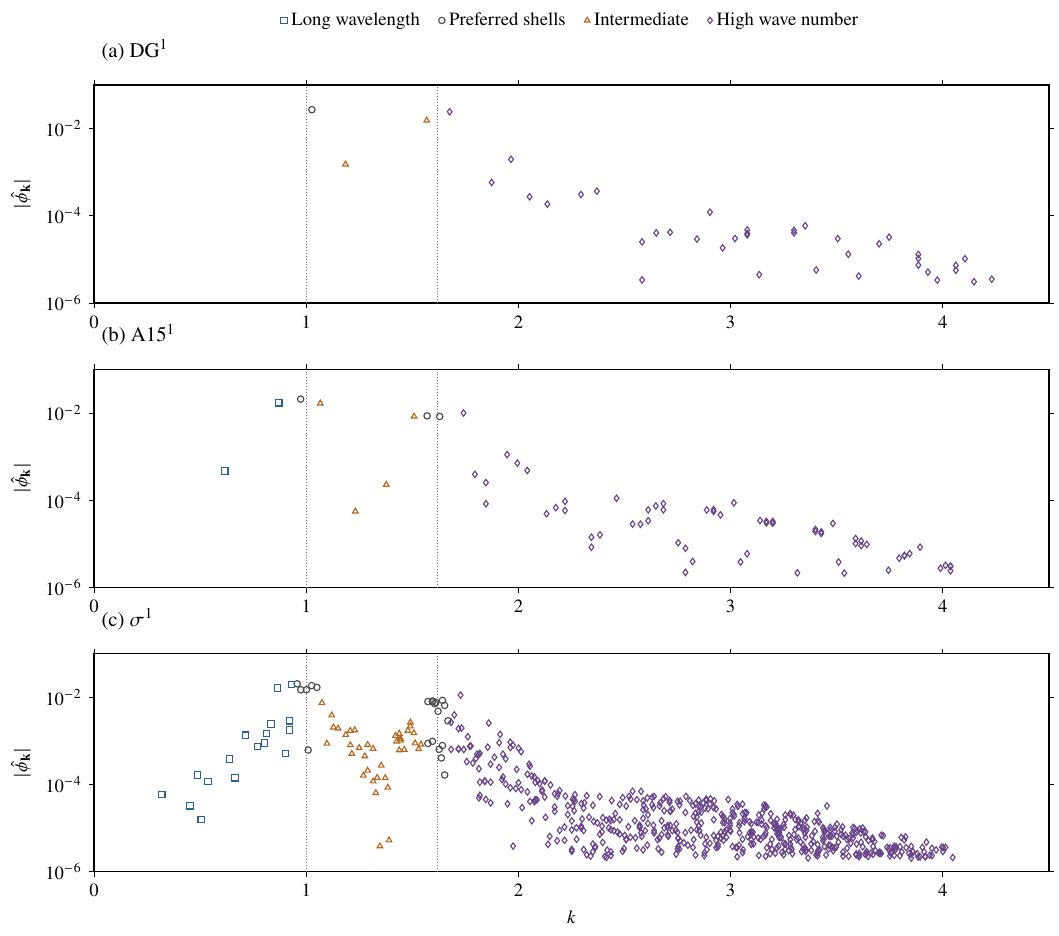}
\caption{Fourier coefficient magnitudes versus wave number for (a) DG$^1$, (b) A15$^1$, and (c) $\sigma^1$ at $q=2\cos(\pi/5)$, $\Delta=0$, $\delta=0.2$, and $(\tau,\gamma)=(-0.1,0.9)$. Symbols distinguish the four mode groups defined in the text. Only coefficients satisfying $|\hat\phi_{\mathbf k}|>10^{-4}\max_{\mathbf k\ne0}|\hat\phi_{\mathbf k}|$ are shown; dotted lines mark $k=1,q$.}\label{fig:dg-fk-spectra}
\end{figure}

To compare the roles of different wave-number ranges in the three-dimensional phases, we examine converged DG$^1$, A15$^1$, and $\sigma^1$ states at the same point, $q=2\cos(\pi/5)$, $\Delta=0$, $\delta=0.2$, and $(\tau,\gamma)=(-0.1,0.9)$. Figure~\ref{fig:dg-fk-spectra} shows their Fourier coefficient magnitudes in the groups $C$, $L$, $M$, and $H$ defined in Sec.~\ref{ssec:mode-accounting}. The outer modes fall into a low-wave-number band $L$ ($0<k<0.95$) and a high-wave-number band $H$ ($k>q+0.05$). For DG$^1$, essentially all of the outer-mode sum of squared Fourier coefficient magnitudes lies in $H$, with the largest outer peak at $k=1.676$. For A15$^1$ and $\sigma^1$, the largest outer peaks lie below the first shell, at $k=0.870$ and $0.930$, respectively. The low-wave-number fraction $A_L^2/(A_L^2+A_H^2)$ is $72.8\%$ for A15$^1$ and $80.9\%$ for $\sigma^1$.

The energy comparison uses the same converged fields, with the cell and retained Fourier coefficients fixed throughout. To separate mixed couplings without double counting, we extend the decomposition of $L$ and $H$ to include $M$:
\begin{align}
F_X &= F[C+X]-F_C,\qquad X\in\{L,M,H\},\nonumber\\
F_{XY} &= F[C+X+Y]-F_C-F_X-F_Y,\qquad X\ne Y,\nonumber\\
F &= F_C+F_L+F_M+F_H+F_{LM}+F_{LH}+F_{MH}+F_{LMH}.
\label{eq:dg-fk-mode-decomposition}
\end{align}
The last equation defines $F_{LMH}$ as the remaining contribution. Each noncharacteristic contribution contains exactly the groups indicated by its subscript, with modes from $C$ allowed but not required. Mixed terms arise only from the cubic and quartic local energies. The earlier intermediate-mode removal contribution is therefore $F_{\rm mid}=F_M+F_{LM}+F_{MH}+F_{LMH}$. Direct removal of $L$, $M$, or $H$ eliminates every term containing that group, so the three removal effects are not additive.

\begin{figure}[!htbp]
\centering\includegraphics[width=\textwidth]{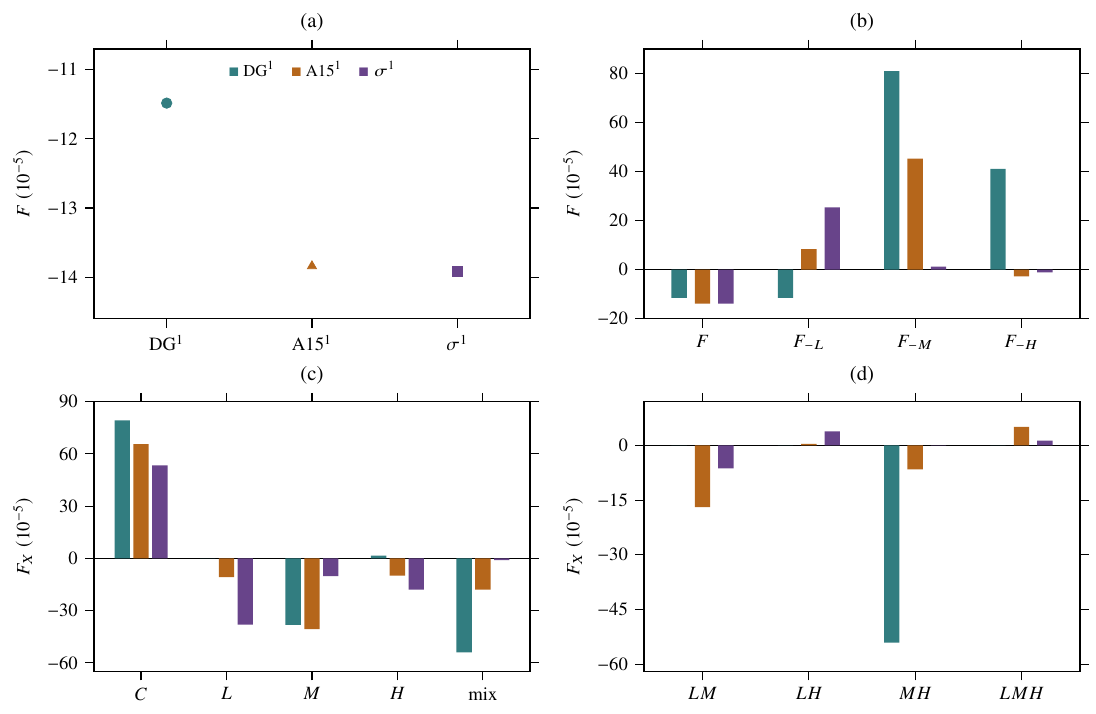}
\caption{Free-energy comparison of DG$^1$, A15$^1$, and $\sigma^1$ at the point in Fig.~\ref{fig:dg-fk-spectra}. (a) Complete-state free energies. (b) Energies after removing $L$, $M$, or $H$, denoted by $F_{-L}$, $F_{-M}$, and $F_{-H}$, with the cell and retained coefficients fixed. (c) Additive contributions $F_X$ for the indicated groups in Eq.~\eqref{eq:dg-fk-mode-decomposition}, with $F_{\rm mix}=F_{LM}+F_{LH}+F_{MH}+F_{LMH}$. (d) The four mixed contributions. Energies are in units of $10^{-5}$.}\label{fig:dg-fk-energy}
\end{figure}

The fixed-field removal energies show the same distinction between the two outer bands [Fig.~\ref{fig:dg-fk-energy}(b)]. Removing $H$ from DG$^1$ raises its energy by $52.5\times10^{-5}$, while removing $L$ has a negligible effect. For A15$^1$ and $\sigma^1$, removing $L$ costs about two and three times as much, respectively, as removing $H$. This difference affects the ordering of the three structures. The complete states satisfy $F^{\sigma^1}<F^{\rm A15^1}<F^{\rm DG^1}$ [panel (a)], while after removing $L$ the order is $F_{-L}^{\rm DG^1}<F_{-L}^{\rm A15^1}<F_{-L}^{\sigma^1}$. Removing $H$ makes A15$^1$ lower than $\sigma^1$, and removing $M$ preserves the complete-state ordering.

At this parameter point, the dominant outer modes therefore lie above the $q$ shell for DG$^1$ and below the $k=1$ shell for both Frank--Kasper structures. The energy decomposition shows how these bands contribute [Fig.~\ref{fig:dg-fk-energy}(c),(d)]. In DG$^1$ the high-wave-number modes lower the energy primarily through their coupling to the intermediate modes $M$. In A15$^1$ and $\sigma^1$, both $F_L$ and the $L$--$M$ coupling are favorable.

\clearpage

\FloatBarrier
\bibliography{ref}